\documentclass[acmsmall,screen,nonacm]{acmart}
\AtBeginDocument{%
  }

\usepackage{framed}
\colorlet{shadecolor}{gray!8}
\usepackage{graphicx}
\usepackage{wrapfig}
\usepackage{listings}
\usepackage{xcolor}
\lstdefinestyle{ov}{
  basicstyle=\ttfamily\scriptsize,
  columns=fullflexible,
  keepspaces=true,
  frame=single, framerule=0.3pt, rulecolor=\color{black!25},
  xleftmargin=2pt, xrightmargin=2pt,
  aboveskip=2pt, belowskip=2pt,
  showstringspaces=false}

\usepackage{listings}

\lstdefinestyle{src}{
    basicstyle=\ttfamily\footnotesize,
    breaklines=true,
    columns=fullflexible,
    keepspaces=true,
    showstringspaces=false
}

\begin{document}

\title{The Price of Control: An Empirical Study of Programming Representations and Profiling for LLM-Driven GPU Kernel Optimization}

\author{Tara Saba}
\orcid{0009-0004-1079-709X}
\affiliation{%
  \institution{University of Toronto}
  \city{Toronto}
  \country{Canada}
 }
\email{tara.saba@mail.utoronto.ca}

\author{Xujie Si}
\orcid{0000-0002-3739-2269}
\affiliation{%
  \institution{University of Toronto}
  \city{Toronto}
  \country{Canada}
 }
\email{six@cs.toronto.edu}

\author{Fan Long}
\orcid{0000-0001-7973-1188}
\affiliation{%
  \institution{University of Toronto}
  \city{Toronto}
  \country{Canada}
}
\email{fanl@cs.toronto.edu}
\renewcommand{\shortauthors}{Saba et al.}

\begin{abstract}
The efficiency of modern AI workloads depends on high-performance GPU
kernels, yet writing them is hard: programmers must manage parallelism,
the memory hierarchy, and hardware-specific instructions.
Large language models (LLMs) are increasingly used to generate and
optimize such kernels, in languages that differ in which implementation
decisions they leave to the programmer and which to the compiler, from
Triton to CuTe, CUDA, and PTX, yet none was designed with an LLM
programmer in mind.
We present an empirical study of how programming representation
affects LLM-driven GPU kernel optimization.
We study five LLMs across four representations (Triton, CuTe, CUDA, and
PTX) under three profiling regimes on 25 KernelBench Level~1 operators
using an NVIDIA RTX~4090.
Our results show that effective GPU kernel optimization depends
jointly on programming representation, model capability, and
the timing of profiling feedback.
Representation acts as an \emph{optimization prior}, shaping which
implementation decisions models make or delegate to compilers.
The two strongest models, Kimi~K3 and GPT-5.6~Sol, benefit most from
CuTe's explicit control, while the other three perform best with
Triton's higher-level abstraction.
Profiling benefits depend on this match: immediate feedback improves
PTX speedup by $26.6\%$ on average but reduces Triton's by $8.7\%$.
Yet models cannot reliably identify their best representation before
generation: they never select CuTe or PTX, and self-selection
underperforms the best fixed choice for four of five models.
A per-kernel oracle yields $6.8$--$26.3\%$
additional geometric mean speedup over each model's best fixed choice.
This gap motivates jointly adapting representation and feedback
using measured model--workload behavior, and informs how languages
for LLM kernel programmers should be designed. Code available at https://github.com/taratt/kernelscape.git 
\end{abstract}




\maketitle

\section{Introduction}
\label{intro}

The efficiency of modern AI workloads depends critically on the
performance of their GPU kernels. To write these kernels, programmers
can choose among languages at very different levels of abstraction.
PTX is a virtual instruction set intended primarily as a stable target
for compilers. CUDA exposes the GPU execution model---threads, shared
memory, and synchronization---directly in C++. CuTe~\cite{cute}, part of NVIDIA's
CUTLASS library, adds a layout algebra for describing how tensors map
onto threads and memory, and is aimed at expert library developers.
Triton raises the level further: the programmer writes block-level
programs, and the compiler decides much of the thread mapping, memory
staging, and instruction selection~\cite{tillet2019triton}.
We refer to these collectively as \emph{programming representations}.
Each encodes a different division of labor between programmer and
compiler, and none was designed with an LLM programmer in mind.

Consider what it takes to use the GPU's tensor cores. In Triton, the
programmer calls \texttt{tl.dot} on two tiles, and the compiler selects
the instruction, the register layout of its operands, and the
shared-memory staging that feeds it. 
In PTX, the programmer must select a supported
\texttt{mma.sync} instruction shape, provide operands
in the required per-thread register-fragment layout,
and manage any necessary data movement and
synchronization.
 CuTe and CUDA
sit in between. For a human expert, the extra control of a low-level
representation is the price of performance the compiler cannot find on
its own. But which representation should a large language model (LLM)
write in: one that hands it this control, or one that delegates it to
the compiler?

The question is increasingly practical. LLMs and LLM-powered agents now
generate and optimize GPU kernels~\cite{ouyang2025kernelbench,
liao2025kernelevolve, godoy2023evaluation}, typically in an iterative
loop that generates a candidate, checks its correctness, measures its
performance, and revises it using the collected
feedback~\cite{saba2026cutegen, zhang2025cudaforge, andrews2025gpu}.
This new kind of programmer has a different cost profile from a human
expert. Verbose code costs it tokens rather than effort; its fluency in
a representation is shaped by how often that representation appears in
its training data rather than by years of practice; and it consumes
compiler errors and profiler output as text in a bounded context, one
revision at a time. There is no a priori reason to expect that the
representation best suited to a human expert is also best suited to an
LLM.

Ultimately, this is a question of language design: what makes a GPU
programming representation effective for an LLM programmer? Answering
it first requires evidence about how existing representations interact
with LLM optimizers, and that evidence is scarce. Most LLM-driven kernel
systems commit to a single representation---CUDA~\cite{zhang2025cudaforge},
Triton~\cite{li2025tritonforge}, CuTe~\cite{saba2026cutegen}, or
PTX~\cite{zhang2026ptxbench}. Systems that support several assign them
by kernel type rather than comparing them~\cite{jaber2026autokernel}, and
existing cross-representation comparisons cover narrower slices,
typically two representations, a single model, or one workload domain,
and reach conflicting recommendations~\cite{xing2026flashinfer, kumar2026datakernelbench, saba2026cutegen}.
Yet the choice clearly matters: under the same optimization budget,
GPT-5.6 Luna reaches a 1.30$\times$ geometric-mean speedup over PyTorch
in Triton but only 0.34$\times$ in PTX, averaged across profiling
regimes. Tensor-core-capable constructs appear in 75.4\% of the fastest
Triton matrix-multiplication and convolution kernels that LLMs
produced, but in only 3.1\% of the fastest PTX kernels, even though PTX
exposes the same tensor-core instructions directly through
\texttt{mma.sync}.

The underlying trade-off plays out under a finite optimization budget.
Explicit control can enable specialized implementations, but exploiting
it requires the model to coordinate implementation details and preserve
correctness across successive transformations. Compiler-managed
abstractions reduce this burden while constraining what the model can
express directly. We therefore ask:

\noindent\emph{How does programming representation affect LLM-based
kernel optimization across models and workloads?}

Hardware profiling adds a second dimension. Profiling can help a model
identify bottlenecks, but access to it does not guarantee better
optimization: raw profiling metrics can fail to improve, or even
reduce, the speedup an LLM-based optimizer achieves~\cite{saba2026cutegen}.
Acting on a bottleneck requires constructing a valid transformation in
the chosen representation, so the same observation may be easy to
exploit in one representation and hard in another. Timing may matter
too: early profiling can guide the initial direction but can also
redirect a search whose structure is still changing, while delayed
profiling leaves fewer rounds in which to use it. We therefore also ask:

\noindent\emph{How do the benefits of hardware profiling depend on
programming representation, model, and feedback timing?}

\noindent\textbf{This paper.} We answer these questions with a
controlled empirical study in which the programming representation is
the manipulated variable. Five LLMs optimize 25 KernelBench
Level~1 operators~\cite{ouyang2025kernelbench} in Triton, CuTe, CUDA,
and PTX on an NVIDIA RTX~4090, under three profiling regimes that differ
only in when Nsight Compute feedback becomes available, for a total of
1{,}500 optimization trajectories. To isolate the effect of
representation, every configuration shares the same search procedure,
optimization depth, and repair budget, and follows a single active
lineage without beam search, so differences reflect the difficulty of
producing valid transformations rather than additional search.
Optimization prompts and debugging guides instantiate the same decision
procedure in every representation, and repairs must fix bugs in the
representation's own terms, never by falling back to a simpler kernel,
a library call, or another representation. Every kernel is validated
against its PyTorch reference, and kernels that gain speed by computing
in a lower-precision datatype, such as FP16, are rejected
(\S\ref{sec:Method}). To our knowledge, no prior study varies
representation, model, and feedback timing jointly under a common search
and repair policy. We refine the two questions above into four research
questions in our evaluation.

For the first question, we find that the most effective division of
labor depends on the model. Kimi~K3 and GPT-5.6~Sol, the two strongest
models in our cohort according to public coding and reasoning
benchmarks~\cite{tbench2026v4, datacurve2026deepswe, team2026kimi},
achieve their highest aggregate speedup with CuTe, which pairs explicit
control with structured abstractions, although GPT-5.6 Sol's margin over
Triton is small. The other three perform best with Triton, which
delegates the most to the compiler, and are more sensitive to
representation choice. Control without structure pays off for no model
in aggregate: PTX yields the lowest aggregate speedup for every model,
improves over its initial kernel less reliably during search, leaves the
most errors unresolved, and consumes the most tokens. Source-level
analysis suggests why: the representation acts as an \emph{optimization
prior}, determining which implementation decisions remain in the
program for the model to make and which hardware features it can reach
by delegating them to the compiler (\S\ref{sec:case-studies}).

The best division of labor also varies across workloads, and models
cannot judge it themselves. A per-kernel oracle, an upper bound on what
representation selection could achieve, improves geometric-mean speedup
by 6.8--26.3\% over each model's best fixed representation. Yet when
asked to choose a representation before writing code, the models never
select CuTe or PTX, underestimating their own reliability with explicit
control, and their choices underperform their best fixed representation
for four of five models despite maintaining or improving correctness. A
preliminary case study further finds that switching from CuTe to PTX
mid-trajectory does not recover this headroom (Appendix~\ref{sec:cute-ptx-switch}).

For the second question, we find that the value of hardware feedback
depends on the representation it accompanies and on when it arrives.
Immediate profiling improves PTX speedup for four of five models
(+26.6\% on average) but lowers Triton's (--8.7\%), whereas the effect of delayed profiling on Triton varies by model: it helps or is neutral for the three models that perform best in Triton and hurts the two that prefer CuTe. Feedback also
cannot compensate when a model struggles to transform code in a
representation at all, as for GPT-5.6 Luna in PTX.

Taken together, these results suggest that no single division of labor
among today's representations is best for LLM programmers: the right
one depends on the model, the workload, and the feedback the model
receives. Beyond informing how LLM-driven optimizers should be
configured, our findings provide groundwork for the broader
language-design question of what an effective GPU representation for
LLM programmers should look like.

\noindent\textbf{Contributions:} This paper makes the following
contributions:
\begin{itemize}
\item \textbf{Systematic study:} We present a controlled study of
  LLM-driven GPU kernel optimization in which the programming
  representation is the manipulated variable, spanning five models,
  four representations, and three hardware profiling regimes under
  matched correctness criteria and optimization budgets.

\item \textbf{Representation and capability:} We show that the most
  effective division of labor between model and compiler depends on
  model capability and workload, that per-kernel representation
  selection offers substantial headroom, and that models cannot reliably
  identify the representation that suits them.

\item \textbf{Feedback:} We show that the value of hardware profiling
  depends on the representation it accompanies, on when it arrives, and
  on the model, so a profiling policy that suits one representation need
  not transfer to another.

\item \textbf{Source-level analysis:} We characterize
  representation-dependent differences in optimization categories, edit
  size, failure modes, and access to tensor-core-capable constructs,
  supporting the view of representation as an optimization prior.
\end{itemize}

\section{Overview}
\label{sec:overview}

\begin{figure}[t]
\centering
\includegraphics[width=0.8\linewidth]{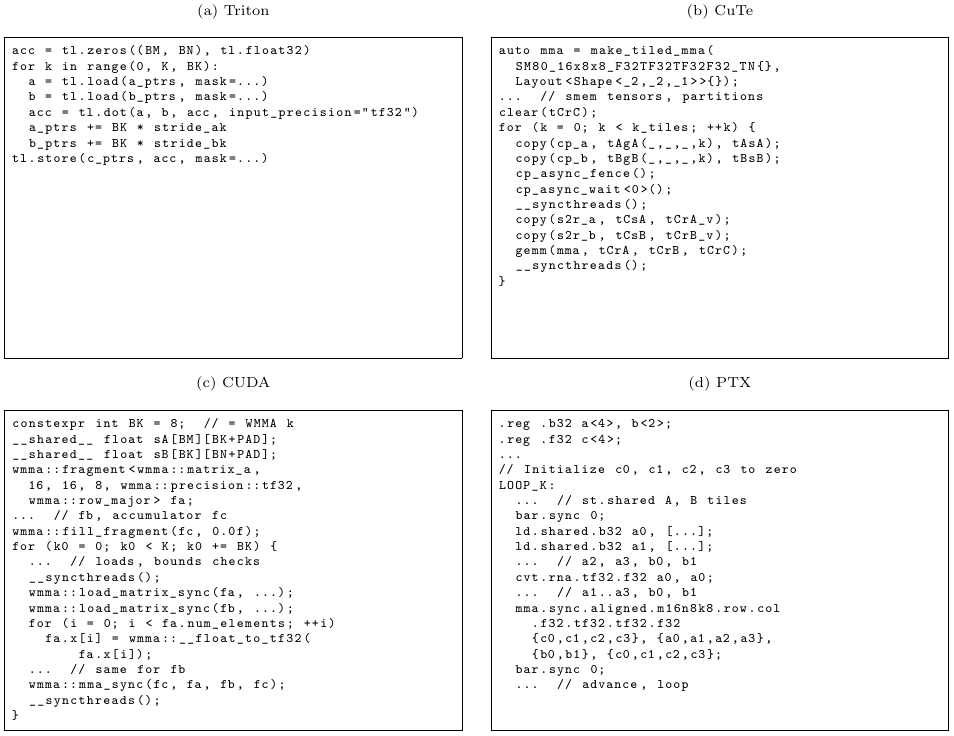}
\caption{Tensor-core matrix multiplication across four
representations (schematic excerpts). Higher-level operations
delegate implementation details to compilers or abstractions,
while lower-level code exposes more of these details to the model.}
\label{fig:overview}
\end{figure}

Programming representations differ not only in syntax, but also
in which optimization decisions they expose to the programmer
and how those decisions are expressed. For an LLM optimizer,
this determines both the transformations it can attempt and
the implementation details it must coordinate.
Figure~\ref{fig:overview} illustrates this distinction using
tensor-core matrix multiplication. Triton expresses the operation
through \texttt{tl.dot}, delegating instruction selection and
operand mapping to the compiler. CuTe exposes tiled MMA and
memory movement through layout and copy abstractions.
CUDA requires explicit staging and synchronization while
\texttt{wmma} abstracts register fragments. PTX exposes the
MMA instruction and its register operands directly.
Although all four express the same computation, they place
different demands on the model.

These differences also shape how optimizations are expressed.
In Triton, changing work partitioning or reduction parallelism
may require only a few parameter changes, whereas modifying
memory layouts or staging in CUDA and PTX can require coordinated
changes to indexing, data movement, and synchronization.
CuTe exposes many of these choices through structured layout,
copy, and MMA abstractions. Thus, greater control offers more
opportunities for specialization but also increases the
implementation details an optimizer must preserve.

This trade-off appears in real optimization trajectories.
On a matrix multiplication with a large reduction dimension,
GPT-5 parallelizes the reduction across thread blocks in
Triton with four changed lines, reducing runtime from
$33.4$ to $1.32$\,ms. The corresponding CUDA transformation
requires 29 changed lines.

We study how these trade-offs affect LLM-driven optimization
by varying representation across five models and three
profiling regimes while holding the search procedure,
budget, and validity checks fixed.
Beyond performance and correctness (RQ1--RQ3), we examine
search reliability (RQ4) and the source-level transformations
behind improvements and regressions
(\S\ref{sec:case-studies}--\S\ref{sec:source-level}).
These measurements test how representation shapes not just
the resulting kernels, but the optimization process itself.

\section{Kernel Generation Framework}
\label{sec:Method}
\begin{wrapfigure}{r}{0.4\linewidth}
\vspace{-10pt}
\centering
\includegraphics[width=\linewidth]{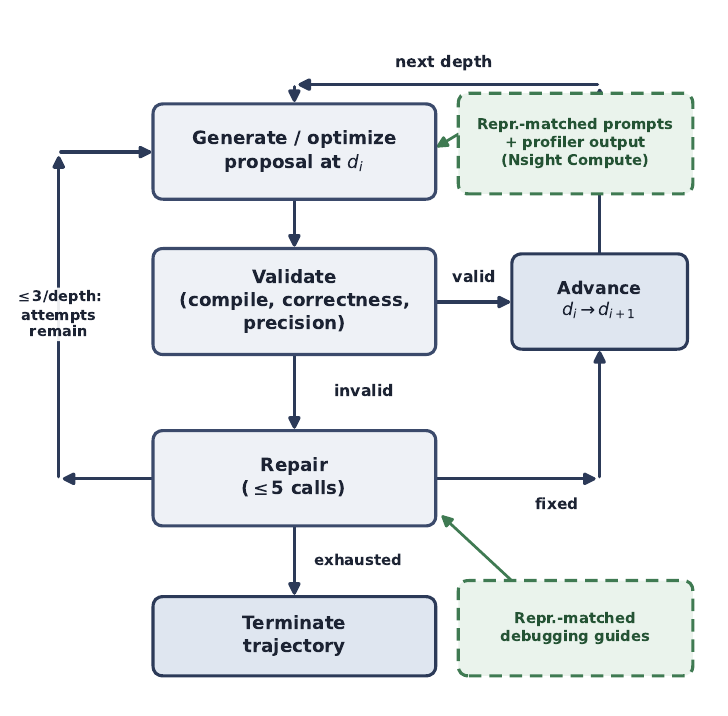}
\caption{The optimization loop. Starting from an initial proposal, each candidate is validated, repaired if invalid, and either advances the trajectory to the next depth or exhausts its attempt and repair budget and terminates. Representation-matched prompts and debugging guides keep this loop comparable across the four representations.}
\label{fig:framework}
\vspace{-10pt}
\end{wrapfigure}
Our framework generates and optimizes GPU kernels across four
programming representations through three coordinated components
(Figure~\ref{fig:framework}): a search procedure governing how each
candidate evolves across optimization depths, generation and repair
machinery kept comparable across representations despite their
differing syntax, and precision and correctness constraints that
evaluate every representation against the same underlying computation.


\paragraph{Optimization procedure.}
Starting from the PyTorch reference implementation, the model generates
an initial kernel at depth $d_0$ and repeatedly proposes, validates,
and repairs successors (Figure~\ref{fig:framework}) until the budget is
exhausted or the maximum depth is reached, maintaining a single active
lineage with no parallel candidates or beam search. Regenerated
proposals and repair calls therefore measure the difficulty of
producing valid transformations in the target representation, rather
than reflecting extra search budget.

\paragraph{Representation-matched generation.}
For each representation we use a matched pair of prompts -- one for the
initial module structure, one for each successor
(Figure~\ref{fig:framework}) -- that instantiate the same decision
procedure: the model classifies the kernel into one of four categories -- matrix multiplication, activation/elementwise, convolution, or other --
then routes to a category-specific menu of exactly one optimization,
keeping the space of moves comparable across representations. Profiler
output, collected via NVIDIA Nsight Compute~\cite{nsight} and available
in the Immediate and Delayed Profiling regimes, follows the same
priority order in all four prompts: kernel-specific
optimization principles, missing structural optimizations, strong
profiler evidence, and minor tuning adjustments. The complete
generation and optimization prompts are available in our repository.

\paragraph{Representation-matched debugging and repair.}
Repair calls (Figure~\ref{fig:framework}) draw on representation-specific
debugging guides that follow a common structure covering algorithmic
intent, data layout, kernel organization, correctness, synchronization,
tensor-core usage, and memory-related pitfalls. All four guides enforce
the same constraint: correctness bugs must be fixed in the target
representation's own terms -- repairing layouts, indices,
synchronization, or fragment mapping -- without falling back to a
simpler kernel, a library call, or a different representation.
Repairs are issued as line-scoped patches rather than full
regenerations, encouraging minimal representation-native fixes.
Matching the prompts, debugging procedure, and repair mechanism
across representations is intended to isolate representation as
the manipulated variable. The complete debugging guides are
available in our repository.

\paragraph{Precision and validity constraints.}
The optimizer must preserve the benchmark's numerical specification
rather than gain performance through a cheaper approximation: keeping
FP32 inputs and outputs while computing intermediate arithmetic in FP16
or BF16 is rejected as a precision violation, even if it passes the
correctness tolerance. Prior studies show that LLMs might reduce the precision of the computation as a means to gain speedups over the reference~\cite{saba2026cutegen}. We therefore explicitly guard against this in our validity checks. The one exception is TF32 Tensor Core execution,
treated as a hardware execution mode rather than a precision reduction,
since FP32 values are still consumed, produced, and accumulated in FP32
with only the tensor-core multiply's internal mantissa truncated. TF32 is the only FP32-operand tensor-core
path on our RTX 4090 (Ampere-generation or later), since neither the
CUDA/CuTe \texttt{wmma} API nor the PTX \texttt{mma.sync} instruction
exposes any other FP32 variant on this hardware. Instruction selection
and compiler lowering are otherwise unconstrained, as long as
arithmetic stays in the declared datatype and correctness holds.
\section{Experiments}
We evaluate LLM-driven GPU kernel generation and optimization across four programming representations---Triton, CuTe, CUDA, and PTX---and under different levels of hardware profiling feedback. Our experiments examine how these choices affect the performance and correctness of the generated kernels, whether their effects vary across models and workloads, and how they influence the optimization process. 
\subsection{Research questions}
We structure our experiments around the following research questions.
 
\begin{itemize}
\item \textbf{RQ1:} How does programming representation interact with model capability?
\item \textbf{RQ2:} How does the representation--capability relationship vary across workloads and tasks?
\item \textbf{RQ3:} How does hardware feedback interact with programming representation?
\item \textbf{RQ4:} How does programming representation shape the optimization process itself?
\end{itemize}
 
RQ1 and RQ2 together characterize how representation and model capability
shape final kernel quality, first in aggregate across models and then
across individual workloads and tasks. RQ3 asks whether hardware
profiling changes this picture, and whether its benefit itself depends
on representation and feedback timing. RQ4 turns from final outcomes to
the optimization process itself, asking whether representations differ
only in where they end up or also in how they get there.

\subsection{Experimental setup}

\paragraph{Hardware and software environment.}
We conduct all experiments on a workstation equipped with a single NVIDIA GeForce RTX 4090 GPU with 24~GB of memory and CUDA 13.0. Generated kernels are compiled and executed through PyTorch 2.8.0, with CuTe kernels additionally using CUTLASS v4.3.0 for its tensor and layout abstractions. All four representations are evaluated on the same hardware, against the same PyTorch reference implementations, with the same correctness and benchmarking methodology. Each configuration is optimized to a maximum depth of 10 ($d_0$ through $d_{10}$), with up to three attempts per depth and five repair calls per proposal, held fixed across all models, representations, and profiling conditions; differences in compilation failures, correctness failures, and repair effort therefore emerge under an identical search and recovery policy.

\paragraph{Programming representations.}
We study four GPU programming representations---Triton, CuTe, CUDA, and PTX---chosen to expose the LLM to substantially different ways of expressing and optimizing the same GPU computation. Triton delegates many implementation decisions to a high-level, block-oriented compiler; CuTe provides composable tensor and layout abstractions while still exposing hardware-oriented concepts needed for high-performance kernels; CUDA exposes the GPU execution model directly through threads, shared memory, and synchronization; and PTX, a virtual instruction-set representation, exposes the most direct control over low-level instructions of the four.

Together, these representations trade off source-level structure, hardware control, and compiler reliance: more control enlarges the space of decisions an LLM must reason about correctly, while more structure delegates decisions to the compiler. We therefore treat representation choice as part of the LLM optimization problem itself.

\paragraph{Benchmark selection.}
We evaluate on a 25-kernel cohort drawn from Level~1 of KernelBench~\cite{ouyang2025kernelbench}, whose tasks---matrix multiplication, convolution, activation, normalization, reduction, and loss---correspond to individual GPU operators well-suited to studying representation: each exposes a well-defined computation implementable independently in any of the four representations, without operator fusion or graph-level restructuring confounding the comparison, so performance differences can be directly attributed to how the model expresses and optimizes the same computation in each representation.

Level~1 tasks also provide a demanding performance baseline, since many of their PyTorch implementations dispatch to highly optimized CUDA libraries such as cuBLAS~\cite{cublas} and cuDNN~\cite{chetlur2014cudnn}, so beating the reference requires more than functional correctness---the generated kernel must be competitive with mature, hardware-tuned code.

Running every model, representation, profiling strategy, and optimization round over the full benchmark would be prohibitively expensive, so we use a fixed 25-kernel cohort throughout, selected to retain Level~1's operation-class distribution (including attention kernels) and fixed independently of any particular model's or representation's performance. Our goal is not to identify the representation that performs best on a favorable subset of kernels, but to compare how different representations behave on the same diverse set of optimization problems.

\paragraph{Models.}
We evaluate five LLMs---Kimi K3~\cite{team2026kimi}, Claude Sonnet 5~\cite{sonnet5}, GPT-5~\cite{gpt5}, GPT-5.6 Luna~\cite{gpt56luna}, and GPT-5.6 Sol~\cite{gpt56sol}---selected to span different model families, generations, and capability--efficiency trade-offs: Kimi K3 is a large open model for long-horizon coding and reasoning; Sonnet 5 is a current-generation proprietary model with strong coding and reasoning capabilities; GPT-5 represents an earlier high-capability generation; and GPT-5.6 Luna and GPT-5.6 Sol are newer, efficiency-oriented reasoning models from the same family~\cite{tbench2026v4, datacurve2026deepswe, team2026kimi}. This combination allows us to evaluate whether preferences for programming representation and hardware feedback persist across models with substantially different capability profiles, rather than being specific to a single model family or generation.


\paragraph{Hardware-profiling regimes.}
We evaluate three regimes differing only in when hardware profiling becomes available. In \emph{No Profiling}, the optimizer never receives it. In \emph{Immediate Profiling}, it is enabled after the initial generation, so every step from $d_1$ onward can use hardware-level feedback. In \emph{Delayed Profiling}, the optimizer runs several steps without profiling first, receiving it only later: after $d_2$ for activation, $d_3$ for loss, $d_5$ for reduction and normalization, and $d_6$ for matrix-multiplication, convolution, and attention kernels---reflecting how much structural work each class needs first, since activation requires comparatively few structural decisions while matmul, convolution, and attention typically need several rounds of tiling and blocking before hardware counters reflect an actionable decision. Once available, profiling remains available for all subsequent steps.

The three regimes use the same optimization depth, recovery policy, correctness checks, and performance measurements---only the point at which profiling is exposed changes---isolating whether hardware feedback is beneficial by itself and whether its usefulness depends on both representation and the stage of optimization.

\paragraph{Correctness and performance measurement.}
Following the KernelBench protocol~\cite{ouyang2025kernelbench}, each kernel is validated against its PyTorch reference before its performance is considered: correctness requires matching output shape and data type and numerical agreement under $\mathrm{atol}=\mathrm{rtol}=10^{-2}$ across 10 randomized input trials. Kernels that fail compilation or any trial are invalid, as are implementations that gain apparent speedup by changing the required precision. Performance uses warm-cache execution (5 warm-up, 100 timed trials), with runtime measured via CUDA events and device synchronization for both kernel and reference; \texttt{torch.compile} is disabled for the baseline. Speedup of kernel $i$ is $S_i=T_{\mathrm{PyTorch},i}/T_{\mathrm{kernel},i}$ using mean execution time across trials, with $S_i>1$ indicating improvement over the reference.
 
\paragraph{Evaluation metrics.}
\label{sec:evalmetrics}
For each task, we retain the fastest valid implementation found along its trajectory and summarize performance with three complementary metrics. \emph{Correct} counts tasks with at least one valid, correct implementation. $\mathrm{fast}_1$ is the fraction of the 25-task cohort where a valid kernel beats the PyTorch reference ($S_i>1$). Compilation failures, correctness failures, and trajectories that never produce a valid implementation count as failures rather than missing observations. Finally, GM (geometric mean) speedup is computed over tasks with a valid correct kernel; because it is conditional on successful generation, we always report it alongside Correct and $\mathrm{fast}_1$ to separate success-conditional performance from reliability. Table~\ref{tab:main-results} also reports the arithmetic mean (AM) speedup over the full cohort, with failed tasks counted as zero rather than excluded; unlike GM, AM can be dominated by a few especially fast kernels, which is itself informative. Additional robustness, fallback-inclusive GM, and sensitivity analyses are
provided in Appendix~\ref{app:robustness}.

\paragraph{AI Use.}
We use five LLMs (Kimi K3, Sonnet 5, GPT-5, GPT-5.6 Luna,
and GPT-5.6 Sol) to generate, debug,
and optimize GPU kernels. GPT-5.6 Sol is also used to classify
source-level transformations, as described in
sections \ref{sec:case-studies}, ~\ref{sec:source-level}, and Appendix \ref{app:source}.
Generated kernels undergo automated compilation, correctness,
and precision validation. The experimental design, evaluation
methodology, and interpretation of results remain the
responsibility of the authors.

\subsection{RQ1: Representation and Model Capability}
 
\begin{table*}[t]
\centering
\caption{
Performance across programming representations and hardware-profiling
regimes on the 25-kernel cohort (GM, AM, Correct, and $\mathrm{fast}_1$
are defined in \S\ref{sec:evalmetrics}, failure-inclusive GM in
Appendix~\ref{app:robustness}).
Bold marks the best
representation per model and regime (GM, Correct, and $\mathrm{fast}_1$
only). Failure-inclusive GM preserves all pooled representation
rankings (Appendix~\ref{app:robustness}).
}
\label{tab:main-results}
\small
\setlength{\tabcolsep}{2.5pt}
\begin{tabular}{llcccc|cccc|cccc}
\toprule
& &
\multicolumn{4}{c|}{No Profiling} &
\multicolumn{4}{c|}{Delayed Profiling} &
\multicolumn{4}{c}{Immediate Profiling} \\
Model & Rep. &
GM & AM & Correct & $\mathrm{fast}_1$ &
GM & AM & Correct & $\mathrm{fast}_1$ &
GM & AM & Correct & $\mathrm{fast}_1$ \\
\midrule
 
Kimi K3
& Triton & 1.738 & 2.43 & \textbf{25/25} & 64\% & 1.662 & 2.29 & \textbf{25/25} & 64\% & 1.680 & 2.40 & \textbf{25/25} & 68\% \\
& CuTe & \textbf{1.926} & 2.67 & 23/25 & \textbf{72\%} & 1.731 & 2.91 & 24/25 & 68\% & \textbf{2.060} & 3.07 & \textbf{25/25} & \textbf{92\%} \\
& CUDA & 1.850 & 2.52 & \textbf{25/25} & \textbf{72\%} & \textbf{1.850} & 3.03 & \textbf{25/25} & \textbf{76\%} & 1.465 & 2.53 & \textbf{25/25} & 64\% \\
& PTX & 1.227 & 1.99 & \textbf{25/25} & 44\% & 1.199 & 2.31 & \textbf{25/25} & 56\% & 1.842 & 3.24 & \textbf{25/25} & 76\% \\
\midrule
 
Sonnet 5
& Triton & \textbf{1.526} & 2.12 & 24/25 & \textbf{60\%} & \textbf{1.535} & 2.22 & \textbf{25/25} & \textbf{64\%} & \textbf{1.220} & 1.89 & \textbf{25/25} & \textbf{52\%} \\
& CuTe & 1.192 & 2.04 & \textbf{25/25} & \textbf{60\%} & 1.120 & 2.02 & \textbf{25/25} & 52\% & 1.190 & 2.07 & \textbf{25/25} & \textbf{52\%} \\
& CUDA & 1.127 & 1.91 & \textbf{25/25} & 48\% & 0.919 & 1.83 & \textbf{25/25} & 48\% & 1.040 & 2.04 & \textbf{25/25} & 40\% \\
& PTX & 0.813 & 1.70 & \textbf{25/25} & 44\% & 0.935 & 2.11 & \textbf{25/25} & 48\% & 1.010 & 2.05 & \textbf{25/25} & 44\% \\
\midrule
 
GPT-5
& Triton & \textbf{1.312} & 1.74 & 22/25 & \textbf{52\%} & \textbf{1.480} & 2.03 & 23/25 & \textbf{56\%} & \textbf{1.132} & 1.42 & 22/25 & \textbf{52\%} \\
& CuTe & 0.796 & 1.49 & 23/25 & 40\% & 0.848 & 1.56 & 23/25 & 52\% & 0.680 & 1.15 & 23/25 & 36\% \\
& CUDA & 0.915 & 1.77 & \textbf{24/25} & \textbf{52\%} & 0.910 & 1.56 & 23/25 & 48\% & 0.889 & 1.78 & \textbf{25/25} & \textbf{52\%} \\
& PTX & 0.367 & 0.82 & 23/25 & 16\% & 0.350 & 1.09 & \textbf{25/25} & 20\% & 0.592 & 1.32 & 23/25 & 36\% \\
\midrule
 
GPT-5.6 Luna
& Triton & \textbf{1.119} & 1.92 & 23/25 & 36\% & \textbf{1.599} & 2.67 & 24/25 & \textbf{52\%} & \textbf{1.169} & 2.30 & \textbf{25/25} & 44\% \\
& CuTe & 1.015 & 1.73 & \textbf{25/25} & \textbf{52\%} & 0.849 & 1.52 & \textbf{25/25} & 48\% & 0.907 & 1.56 & \textbf{25/25} & \textbf{48\%} \\
& CUDA & 0.908 & 1.58 & \textbf{25/25} & \textbf{52\%} & 0.814 & 1.63 & \textbf{25/25} & 44\% & 0.848 & 1.45 & 23/25 & 40\% \\
& PTX & 0.414 & 0.95 & 19/25 & 20\% & 0.246 & 0.75 & 19/25 & 16\% & 0.374 & 0.73 & 17/25 & 8\% \\
\midrule
 
GPT-5.6 Sol
& Triton & 1.798 & 2.36 & \textbf{25/25} & \textbf{72\%} & 1.654 & 2.44 & \textbf{25/25} & 64\% & 1.600 & 2.32 & \textbf{25/25} & 68\% \\
& CuTe & \textbf{1.857} & 3.22 & \textbf{25/25} & \textbf{72\%} & \textbf{1.693} & 2.70 & \textbf{25/25} & \textbf{76\%} & \textbf{1.647} & 2.88 & \textbf{25/25} & \textbf{76\%} \\
& CUDA & 1.663 & 2.51 & \textbf{25/25} & \textbf{72\%} & 1.544 & 2.85 & \textbf{25/25} & 64\% & 1.495 & 2.48 & \textbf{25/25} & 60\% \\
& PTX & 1.357 & 2.18 & \textbf{25/25} & 56\% & 1.345 & 1.95 & \textbf{25/25} & 60\% & 1.456 & 2.58 & \textbf{25/25} & 60\% \\
 
\bottomrule
\end{tabular}
\end{table*}

Table~\ref{tab:main-results} reports performance and correctness across the four programming
representations, five models, and three profiling regimes.
Table~\ref{tab:repr-profile} summarizes each model's GM speedup by representation, averaged
across profiling regimes, alongside its overall capability score
(GM pooled over all representations and regimes) and the coefficient
of variation (CV) across its four representation scores.
These summaries reveal both which representation performs best for
each model and how much performance varies with representation choice.
Throughout this section, capability refers to overall performance on
this benchmark.

\paragraph{Stronger models can benefit from more explicit
implementation control.}
The two models with the highest overall benchmark performance,
Kimi~K3 and GPT-5.6~Sol, achieve their highest aggregate GM speedup
with CuTe.
For Kimi~K3, CuTe reaches $1.91\times$, compared with $1.69\times$
for Triton; for GPT-5.6~Sol, the corresponding values are
$1.73\times$ and $1.68\times$.
The other three models---Sonnet~5, GPT-5, and GPT-5.6~Luna---all
perform best with Triton.
The stronger models also have flatter representation profiles:
CV is $0.118$ for Kimi~K3 and $0.097$ for GPT-5.6~Sol,
compared with $0.421$ for GPT-5 and $0.458$ for GPT-5.6~Luna.
Thus, higher benchmark capability is associated with both a preference
for CuTe over Triton and a smaller performance penalty when using
other representations.

This pattern reflects the division of implementation work between
the model and compiler introduced in Section~\ref{intro}.
Triton delegates many implementation decisions to compiler lowering,
whereas CuTe exposes additional hardware-oriented choices while
retaining tensor and layout abstractions.
The source-level analysis in Section~\ref{sec:case-studies}
illustrates this difference: on-chip/pipeline changes account for
$15.8\%$ of valid CuTe transitions, compared with $4.1\%$ for
Triton (Table~\ref{tab:opt-taxonomy}).
The stronger models' preference for CuTe suggests that they can
benefit from managing more of these decisions explicitly, while
the other models benefit more from Triton's compiler-managed
structure.

\paragraph{Greater low-level control alone does not produce
better performance.}
The benefit of additional control does not extend monotonically
to PTX.
Despite exposing the most direct instruction-level control among
the representations studied, PTX has the lowest aggregate GM
speedup for every model in Table~\ref{tab:repr-profile}.
Even Kimi~K3 and GPT-5.6~Sol achieve only $1.42\times$ and
$1.39\times$ with PTX, compared with $1.91\times$ and
$1.73\times$ with CuTe.
The gap is substantially larger for GPT-5.6~Luna, whose GM falls
from $1.30\times$ with Triton to $0.34\times$ with PTX.

A plausible explanation is that additional control may increase implementation burden without ensuring
the model to exploit available hardware features.
Section~\ref{sec:case-studies} provides evidence: valid PTX transitions
change $102.3$ LOC on average, compared with $22.1$ for Triton
(Table~\ref{tab:opt-taxonomy}), consistent with a larger source-level
implementation burden.
Tensor-core-capable constructs appear in only $3.1\%$ of audited PTX
matmul and convolution kernels, compared with $75.4\%$ for Triton
(Table~\ref{tab:tc-usage}).
These observations support viewing representation as an
\emph{optimization prior}: it shapes both the decisions the model
must implement and the compiler-supported paths it can readily access.

\paragraph{Representation affects optimization effectiveness
even when correctness is unchanged.}
The performance differences cannot be explained solely by whether
a model produces valid code.
For example, under delayed profiling, GPT-5.6~Sol achieves
$25/25$ Correct in every representation, yet CuTe reaches
$1.693\times$ GM with $\mathrm{fast}_1=76\%$, compared with
$1.345\times$ and $60\%$ for PTX.
Representation therefore changes both the speed of correct kernels
and how often they outperform PyTorch, even at identical
correctness rates.
For GPT-5.6~Luna, the PTX penalty additionally includes reliability:
PTX achieves only $17$--$19/25$ Correct across profiling regimes,
whereas the other representations achieve $23$--$25/25$.

Producing a correct implementation and discovering a fast one
place different demands on the model.
A model may coordinate enough implementation detail to preserve
correctness while still struggling to identify and realize
profitable optimizations.
For some model--representation combinations, the same implementation
burden also prevents the search from producing a correct kernel.

\noindent\fbox{\parbox{\dimexpr\linewidth-2\fboxsep-2\fboxrule\relax}{%
\textbf{Finding.}
The most effective representation depends on model capability:
Kimi~K3 and GPT-5.6~Sol perform best with CuTe's combination of
structure and explicit implementation control, while the other
three models perform best with Triton.
Useful abstraction remains important even for the strongest
models---PTX is weakest in aggregate for all five---and
representation affects optimization success beyond its effect
on correctness.}}

\begin{table}[t]
\centering
\caption{Representation profile and capability by model (GM speedup,
averaged over profiling regimes; CV = coefficient of variation across
representations), sorted by capability.}
\label{tab:repr-profile}
\small
\setlength{\tabcolsep}{5pt}
\begin{tabular}{lcccc@{\hspace{6pt}}|@{\hspace{6pt}}rr}
\toprule
Model & Triton & CuTe & CUDA & PTX & Cap. & CV \\
\midrule
Kimi K3      & 1.69 & \textbf{1.91} & 1.72 & 1.42 & \textbf{1.66} & 0.118 \\
GPT-5.6 Sol  & 1.68 & \textbf{1.73} & 1.57 & 1.39 & 1.58 & \textbf{0.097} \\
Sonnet 5     & \textbf{1.43} & 1.17 & 1.03 & 0.92 & 1.12 & 0.193 \\
GPT-5.6 Luna & \textbf{1.30} & 0.92 & 0.86 & 0.34 & 0.80 & 0.458 \\
GPT-5        & \textbf{1.31} & 0.77 & 0.90 & 0.44 & 0.78 & 0.421 \\
\bottomrule
\end{tabular}
\end{table}

\subsection{RQ2: Representation, capability, and task}

\begin{figure*}[t]
\centering
\includegraphics[width=0.70\textwidth]{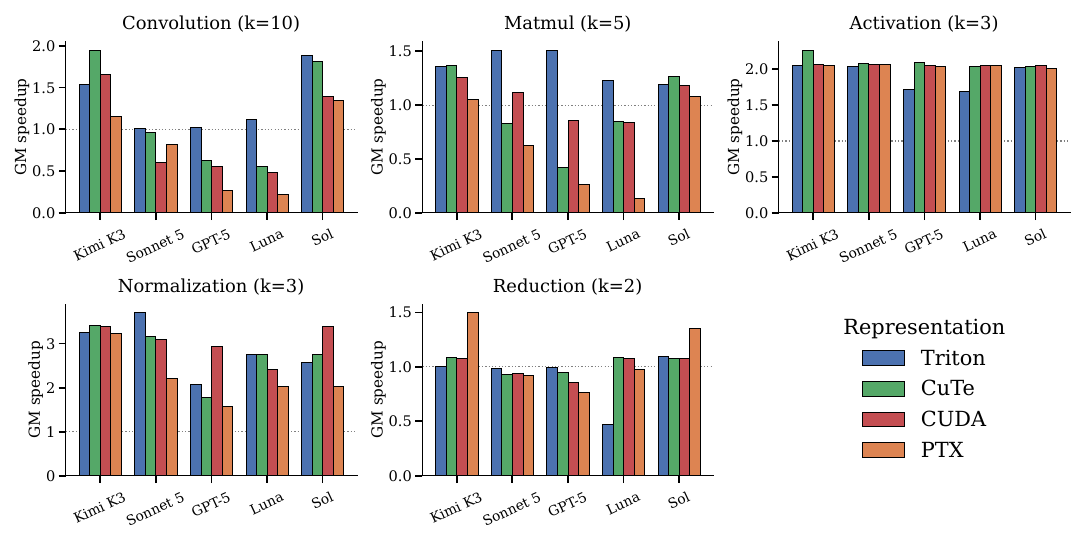}
\caption{GM speedup by representation and model, for the five kernel
classes with $k\geq2$ kernels in our cohort ($k$ shown per panel title;
attention and loss are each $k=1$ and are discussed in the text instead).
Dotted line marks parity with PyTorch ($1.0\times$).}
\label{fig:kernel-class-model}
\end{figure*}

RQ1 shows that representation effectiveness depends on model capability in
aggregate. We next ask whether this relationship is stable across workloads.
Figure~\ref{fig:kernel-class-model} breaks down GM speedup by representation and model for the five
workload classes containing at least two kernels, while Tables~\ref{tab:oracle} and~\ref{tab:selfchosen} examine
whether choosing representations per kernel can exploit this variation.

\paragraph{Representation preference is workload- and capability-dependent.}
The aggregate ordering from RQ1 does not hold uniformly across workload
classes. Activation is almost representation agnostic, with all
model--representation combinations within roughly $1.7$--$2.3\times$ GM.
Convolution favors Triton for four of five models, with Kimi K3 again
preferring CuTe. Matmul shows a similar capability split: Triton and CuTe are
nearly tied for Kimi K3 ($1.36\times$ vs.\ $1.37\times$) and GPT-5.6 Sol
($1.20\times$ vs.\ $1.26\times$), while Triton is clearly ahead for the other
three models.

Normalization and reduction show that the workload effect is not always a
simple Triton--CuTe split. Normalization produces a three-way preference:
Sonnet 5 performs best with Triton, GPT-5 and GPT-5.6 Sol with CUDA, and
Kimi K3 and GPT-5.6 Luna with CuTe. However, the leading margin in each case
is below 1\%, so these differences are better interpreted as near-ties. Attention and loss each contain only one
kernel, making them too small for class-level conclusions, although both still
follow the aggregate trend with PTX performing worst.

Taken together, these results show that workload can either suppress,
preserve, or reverse the aggregate representation preferences from RQ1.
Simple workloads such as activation largely erase representation differences,
convolution and matmul mostly preserve the capability-dependent Triton--CuTe
pattern, while reduction can even make PTX the best choice for the strongest
models. Representation effectiveness therefore depends jointly on the task and
on whether the model can exploit the implementation choices exposed by that
representation.

\paragraph{Per-kernel representation selection provides substantial headroom.}
Table~\ref{tab:oracle} quantifies the cost of committing to one representation. A per-kernel
oracle in the No-Profiling regime improves GM over each model's best fixed
representation by $6.8$--$26.3\%$ while reaching Correct $=25/25$ for every
model. The gains are $12.0\%$ for Kimi K3, $13.3\%$ for GPT-5, $26.3\%$ for
GPT-5.6 Luna, $6.8\%$ for Sonnet 5, and $23.3\%$ for GPT-5.6 Sol. Thus, the
workload-level variation in Figure~\ref{fig:kernel-class-model} creates meaningful performance
opportunities that no single representation captures.

\paragraph{Models cannot reliably identify this opportunity themselves.}
We next asked each model, before generating code, to select the representation
it expected to produce the fastest correct kernel. Across all 125 selections,
the models chose CUDA 88 times and Triton 37 times, and never chose CuTe or
PTX. In contrast, the measured oracle selects CuTe or PTX for 44\% of kernels
on average.

This mismatch reflects conservative estimates of implementation reliability
rather than speed alone. In seven cases, a model ranked CuTe or PTX first for
speed but still selected CUDA or Triton. Mean predicted correctness was $88\%$
for CUDA and Triton, but only $56\%$ for CuTe and $50\%$ for PTX, despite the
roughly 95\% correctness achieved with the full optimization-and-repair
procedure. Consequently, self-selection underperforms the best fixed
representation for four of five models, by as much as $22.0\%$ GM; only GPT-5
improves, by $3.2\%$. Self-selection does not reduce correctness, suggesting
that models trade performance for representations they expect to use more
reliably.

We also investigate whether switching representations within a single
optimization trajectory can recover some of this headroom.
An exploratory CuTe-to-PTX case study with Kimi K3 does not outperform
the single-representation CuTe baselines in GM speedup
(Appendix~\ref{sec:cute-ptx-switch}).
\noindent\fbox{\parbox{\dimexpr\linewidth-2\fboxsep-2\fboxrule\relax}{%
\textbf{Finding.}
Representation effectiveness is a property of the
model--representation--task combination: workload can weaken or even reverse
the aggregate preferences observed in RQ1. Per-kernel selection yields
$6.8$--$26.3\%$ additional GM over the best fixed representation, but models
cannot reliably identify these opportunities themselves, motivating
representation selection based on measured model--workload behavior.}}
 
\begin{table}[t]
\centering
\caption{Per-kernel representation oracle vs.\ each model's best single
representation (No-Profiling regime): for each of the 25 kernels, the
oracle picks whichever representation performs best.}
\label{tab:oracle}
\small
\begin{tabular}{lccc|ccc}
\toprule
& \multicolumn{3}{c|}{Best single repr.} & \multicolumn{3}{c}{Oracle} \\
Model & Repr. & GM & $\mathrm{fast}_1$ & GM & $\mathrm{fast}_1$ & $\Delta$GM \\
\midrule
Kimi K3      & CuTe   & 1.926 & 72.0\% & 2.158 & 88.0\% & +12.0\% \\
GPT-5        & Triton & 1.312 & 52.0\% & 1.487 & 68.0\% & +13.3\% \\
GPT-5.6 Luna & Triton & 1.119 & 36.0\% & 1.413 & 56.0\% & +26.3\% \\
Sonnet 5     & Triton & 1.526 & 60.0\% & 1.630 & 76.0\% & +6.8\% \\
GPT-5.6 Sol  & CuTe   & 1.857 & 72.0\% & 2.289 & 80.0\% & +23.3\% \\
\bottomrule
\end{tabular}
\end{table}
 
\begin{table}[t]
\centering
\caption{Self-chosen representation portfolio: each model selects,
before writing any code, whichever representation it expects to give the
fastest correct submission for that kernel, judged against its own
ability. GM, $\Delta$GM, and $\Delta$Correct measure that choice's
outcome relative to each model's best single representation in
Table~\ref{tab:oracle}.}
\label{tab:selfchosen}
\small
\begin{tabular}{lcccc}
\toprule
Model & CUDA/Triton & GM & $\Delta$GM & $\Delta$Correct \\
\midrule
Kimi K3      & 15/10 & 1.835 & $-4.8\%$  & $+2$ \\
GPT-5        & 12/13 & 1.354 & $+3.2\%$  & $+0$ \\
GPT-5.6 Luna & 25/0  & 0.908 & $-18.8\%$ & $+2$ \\
Sonnet 5     & 20/5  & 1.191 & $-22.0\%$ & $+1$ \\
GPT-5.6 Sol  & 16/9  & 1.836 & $-1.1\%$  & $+0$ \\
\bottomrule
\end{tabular}
\end{table}

\subsection{RQ3: Interaction between hardware feedback and representation}

\begin{figure}[t]
\centering
\includegraphics[width=0.72\linewidth]{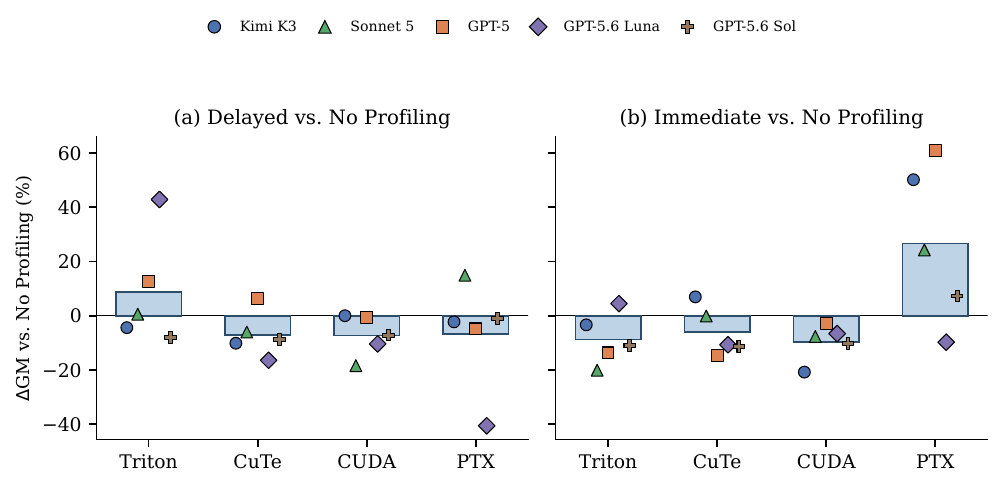}
\caption{Change in GM speedup relative to the No-Profiling baseline, by
representation: (a) Delayed profiling, (b) Immediate profiling. Points are
individual models; bars are the five-model mean. Panels share a
$y$-axis for direct comparison within a representation.}
\label{fig:profiling-delta}
\end{figure}

Table~\ref{tab:main-results} shows that profiling does not benefit all
representations equally. Figure~\ref{fig:profiling-delta} makes this explicit
by plotting the change in GM relative to No Profiling under Delayed and
Immediate feedback.

\paragraph{The most effective profiling schedule depends on the representation.}
PTX benefits strongly from Immediate profiling: GM improves by $50.2\%$,
$61.0\%$, $24.3\%$, and $7.3\%$ for Kimi~K3, GPT-5, Sonnet~5, and
GPT-5.6~Sol, respectively, for a five-model mean of $+26.6\%$. Delayed profiling produces
much smaller and mixed effects, with PTX decreasing by $6.7\%$ on average.
These immediate-profile gains are significantly larger than those of the other
representations ($U=68$, one-sided $p=0.0027$).

Triton’s response is less uniform. Delayed profiling improves GM by $12.8\%$ for GPT-5 and $42.9\%$ for GPT-5.6 Luna, leaves Sonnet 5 approximately unchanged, and lowers it for Kimi K3 and GPT-5.6 Sol (below), so the mean of $8.8\%$ is driven mainly by Luna; Immediate profiling instead reduces Triton GM by $8.7\%$ on average. CUDA and CuTe show no
comparable timing sensitivity and are mildly negative on average under both
schedules ($-6\%$ to $-10\%$).

This contrast is consistent with the optimization trajectories in RQ4: PTX
typically reaches its best implementation earlier and improves over its initial
kernel less often, so Delayed feedback may arrive after much of its productive
search has ended. Triton instead benefits more from receiving profiling after
its higher-level implementation has had time to develop.

\paragraph{Profiling helps only when the model can exploit the feedback.}
GPT-5.6~Luna is the clearest exception to PTX's Immediate-profiling benefit:
its PTX GM decreases under both Delayed ($-40.6\%$) and Immediate
($-9.8\%$) profiling, while its Correct counts are only 19, 19, and 17 across
the three regimes. Hardware feedback therefore cannot compensate when a model
struggles to produce effective transformations in that representation.

A similar pattern appears for Triton: Kimi~K3 and GPT-5.6~Sol are the two
models for which Delayed profiling hurts performance ($-4.4\%$ and $-8.0\%$),
and they are also the two models whose aggregate results in RQ1 favor CuTe.
Thus, profiling effectiveness depends not only on representation and timing,
but also on the model's ability to use that representation.

\begin{figure}[!htbp]
\centering
\includegraphics[width=0.72\linewidth]{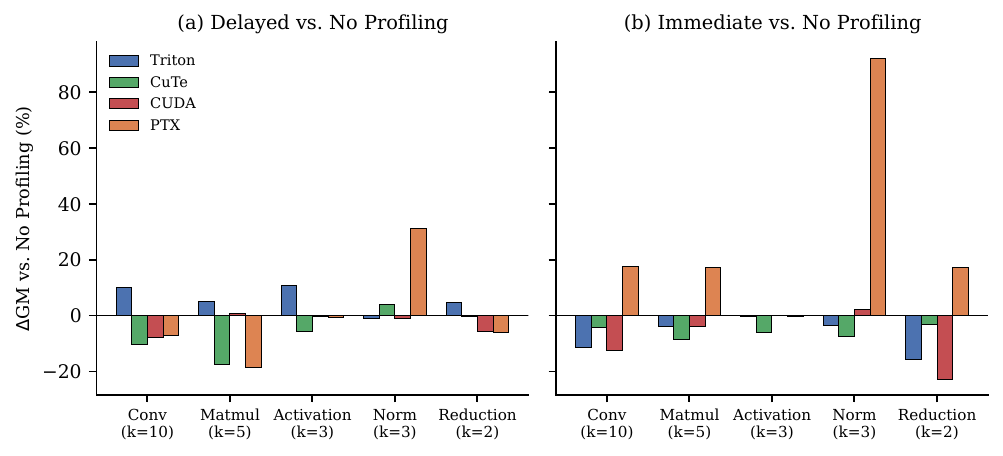}
\caption{Change in GM speedup relative to the No-Profiling baseline, by
kernel class: (a) Delayed profiling, (b) Immediate profiling. Bars are
representations, pooled over all five models. Attention and loss ($k=1$
each) are omitted; their near-zero baselines make percentage deltas
unreliable.}
\label{fig:profiling-delta-bytask}
\end{figure}

\paragraph{The interaction is also workload-dependent.}
Figure~\ref{fig:profiling-delta-bytask} shows that PTX's gains are concentrated
in normalization, where GM improves by $31.4\%$ with Delayed and $92.3\%$
with Immediate profiling, with smaller Immediate gains on convolution, matmul,
and reduction. Triton's Delayed advantage is broader, appearing in four of the
five plotted workload classes, while CUDA and CuTe remain close to flat across
most classes. Attention and loss are omitted because each contains only one
kernel.

\noindent\fbox{\parbox{\dimexpr\linewidth-2\fboxsep-2\fboxrule\relax}{%
\textbf{Finding.}
Hardware profiling is not universally beneficial: its value depends on both
representation and timing. PTX benefits primarily from Immediate feedback,
whereas Triton benefits more from Delayed feedback; these effects further
depend on model capability and workload. Effective optimizers should therefore
use representation-specific rather than uniform profiling policies.}}
 
\subsection{RQ4: Representation and the optimization process}

\begin{figure}[!htbp]
\centering
\includegraphics[width=0.65\linewidth]{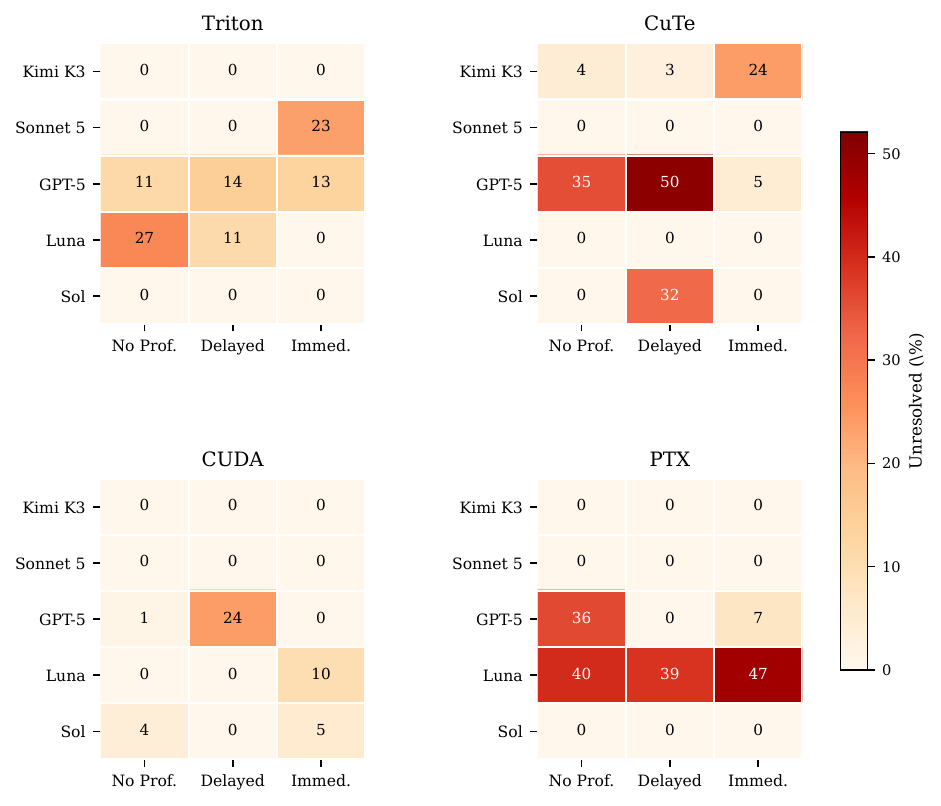}
\caption{Unresolved-error rate by model and profiling regime, one panel
per representation.}
\label{fig:error-heatmap}
\end{figure}

Beyond final performance, representation also shapes how optimization unfolds.
Table~\ref{tab:rq4-trajectory} summarizes improvement from the initial kernel
to the best implementation found, while Table~\ref{tab:rq4-errors} and
Figure~\ref{fig:error-heatmap} characterize repair reliability, failure modes,
and search cost.

\textit{Iterative optimization helps every representation, but PTX progresses less reliably.}
GM roughly doubles from the initial to the best implementation for all four
representations: $2.03\times$ for Triton, $1.84\times$ for CuTe,
$2.05\times$ for CUDA, and $2.06\times$ for PTX. Thus, when optimization
succeeds, its relative benefit is substantial regardless of representation.
The trajectories differ more in how reliably they make progress. Only
$65.7\%$ of PTX kernels improve over $d_0$, compared with $81.7$--$82.7\%$
for the other three representations. PTX also reaches its best implementation
earlier, at median depth 3, compared with 4 for Triton and CuTe and 5 for
CUDA. This is consistent with PTX search stalling earlier rather than
productively using the full optimization budget.

\textit{Repair reliability depends jointly on representation and model capability.}
Across all models and regimes, the fraction of encountered errors left
unresolved is $4.4\%$ for CUDA, $9.7\%$ for Triton, $13.4\%$ for CuTe, and
$28.0\%$ for PTX. However, Figure~\ref{fig:error-heatmap} shows that PTX's
high aggregate failure rate is concentrated in particular models: Kimi~K3,
Sonnet~5, and GPT-5.6~Sol resolve essentially all PTX errors across profiling
regimes.

GPT-5.6~Luna shows the clearest representation-specific failure mode:
$38.5$--$47.3\%$ of its PTX errors remain unresolved regardless of profiling,
while its repair performance is near-perfect elsewhere. GPT-5 shows a
different interaction: its PTX unresolved rate varies strongly with profiling
($35.8\%$ with No Profiling, $7.3\%$ with Immediate, and $0\%$ with
Delayed), while its worst combination is instead CuTe with Delayed profiling
($50.3\%$ unresolved). These cases show that repairability is not a property
of a representation alone, but of the model--representation combination and,
in some cases, the feedback regime.

\textit{Representations change both failure mode and search cost.}
The composition of failures differs substantially across representations.
Compile errors account for $90.3\%$ of Triton's failures, compared with
$73.2\%$ for CuTe, $67.9\%$ for CUDA, and only $41.5\%$ for PTX, whose
failures are therefore majority correctness errors. This is consistent with
Triton's structured compilation process rejecting many invalid transformations
before execution, whereas more PTX failures survive compilation and fail only
during correctness testing.

The same contrast appears in inference cost. PTX consumes the most tokens,
at 270K per kernel and 16.1K per API call, while also requiring the most calls
per kernel (17.0). Triton is cheapest at 160K tokens per kernel and 9.3K per
call despite a similar number of calls. PTX is therefore not only the least
reliable representation to search in aggregate, but also the most expensive;
Section~\ref{sec:case-studies} examines the source-level reasons for this
difference.

\noindent\fbox{\parbox{\dimexpr\linewidth-2\fboxsep-2\fboxrule\relax}{%
\textbf{Finding.}
Programming representation shapes the optimization trajectory itself, not
just final performance. Although iterative refinement roughly doubles
performance for every representation, PTX improves less reliably, reaches its
best result earlier, leaves more errors unresolved, and consumes the largest
inference budget. These costs are strongly model-dependent, showing that
search reliability is determined jointly by representation and model
capability.}}
\begin{table}[t]
\centering
\caption{Optimization trajectory by representation, pooled over models
and regimes. Gain $=\mathrm{GM}_{\text{best}}/\mathrm{GM}_{d_0}$;
\%~Improved is the share exceeding $d_0$.}
\label{tab:rq4-trajectory}
\small
\setlength{\tabcolsep}{4pt}
\begin{tabular}{lccccc}
\toprule
{\footnotesize Repr.} & {\footnotesize GM($d_0$)} & {\footnotesize GM(best)} & {\footnotesize Gain} & {\footnotesize \%~Impr.} & {\footnotesize Depth$^*$} \\
\midrule
Triton & 0.73 & 1.47 & 2.03$\times$ & 82.6\% & 4 \\
CuTe   & 0.67 & 1.23 & 1.84$\times$ & 81.7\% & 4 \\
CUDA   & 0.57 & 1.17 & 2.05$\times$ & 82.7\% & 5 \\
PTX    & 0.39 & 0.80 & 2.06$\times$ & \textbf{65.7\%} & \textbf{3} \\
\bottomrule
\end{tabular}
\\[2pt]
\raggedright\footnotesize $^*$Median depth of the best implementation.
\end{table}

\begin{table}[t]
\centering
\caption{Failure modes and token cost by representation, pooled over
models and regimes. Unresolved is the share of errors never fixed within
the repair budget; Compile share is compile errors as a fraction of all
errors.}
\label{tab:rq4-errors}
\small
\setlength{\tabcolsep}{4pt}
\begin{tabular}{lcccc}
\toprule
{\footnotesize Repr.} & {\footnotesize Unresolved} & {\footnotesize Compile share} & {\footnotesize Tok./kernel} & {\footnotesize Tok./call} \\
\midrule
Triton & 9.7\%  & 90.3\% & 160K & 9.3K \\
CuTe   & 13.4\% & 73.2\% & 214K & 13.0K \\
CUDA   & 4.4\%  & 67.9\% & 187K & 11.3K \\
PTX    & \textbf{28.0\%} & 41.5\% & \textbf{270K} & \textbf{16.1K} \\
\bottomrule
\end{tabular}
\end{table}
 
\subsection{Which Decisions Does the Representation Expose? Optimization Taxonomy and Tensor-Core Access}
\label{sec:case-studies}

The preceding research questions establish that representation affects
performance, correctness, and search behavior.
Here, we examine the source-level changes behind these outcomes:
which optimizations the models perform, how much code those
optimizations change, and which constructs they use to access
tensor-core-capable paths.

Table~\ref{tab:opt-taxonomy} summarizes the optimization categories,
improvement frequency, and edit size of valid, timed optimization
steps, pooled across models and profiling regimes.
The category shares describe the kinds of changes successfully
implemented during search; Faster-prev measures how often these
steps outperform the immediately preceding depth, and Mean edit
counts LOC added plus removed.
To construct the taxonomy, an LLM classifier reviewed each source
delta and assigned one dominant category: work mapping, launch
configuration, global memory, on-chip/pipeline, reduction, or
compute/control.
We exclude initial generations, failed or incorrect steps, and
known false-pass kernels.

\begin{table*}[t]
\centering
\caption{Optimization category mix by representation, pooled over models
and profiling regimes (\% of classified transitions; rows may not sum to
100 due to rounding). Faster-prev is the share of transitions
that improved on the immediately preceding depth. Mean edit is LOC
added plus removed, averaged per transition.}
\label{tab:opt-taxonomy}
\small
\setlength{\tabcolsep}{4pt}
\begin{tabular}{lcccccc|cc}
\toprule
Repr. & Work map. & Launch cfg. & Glob. mem. & On-chip & Reduc. & Comp./ctrl & Faster-prev & Mean edit \\
\midrule
Triton & \textbf{52.0\%} & 11.0\% & 9.8\%  & 4.1\%  & 4.3\% & \textbf{18.9\%} & 44.8\% & 22.1 \\
CuTe   & 37.8\% & 12.0\% & 15.2\% & 15.8\% & 6.8\% & 12.4\% & 46.7\% & 52.1 \\
CUDA   & 36.6\% & \textbf{13.5\%} & 14.1\% & 16.4\% & \textbf{8.5\%} & 10.9\% & \textbf{49.3\%} & 55.4 \\
PTX    & 29.8\% & 11.6\% & \textbf{19.1\%} & \textbf{18.9\%} & 6.0\% & 14.6\% & 48.4\% & 102.3 \\
\bottomrule
\end{tabular}
\end{table*}

\paragraph{Representation shapes the kinds of optimizations
the model performs.}
Triton's valid optimization steps concentrate on work mapping,
which accounts for $52.0\%$ of classified transitions, while
on-chip/pipeline changes account for only $4.1\%$.
PTX exhibits a different distribution: work mapping falls to
$29.8\%$, while on-chip/pipeline and global-memory changes rise
to $18.9\%$ and $19.1\%$, respectively, compared with
$4.1\%$ and $9.8\%$ for Triton.
CuTe and CUDA have closely aligned profiles between these extremes:
work mapping accounts for $37.8\%$ and $36.6\%$ of their
transitions, and on-chip/pipeline changes account for $15.8\%$
and $16.4\%$.

These distributions provide source-level evidence for the
optimization-prior interpretation in RQ1.
Representation changes which implementation decisions remain
explicit in the generated program and therefore available for
the model to revise.
With Triton, the model can adjust work partitioning and tile
structure while delegating much of their lower-level realization
to compilation.
PTX exposes more of the addressing, memory movement, and staging
decisions directly, making these a larger part of the model's
observed optimization activity.
The similarity between CuTe and CUDA is consistent with their
shared foundation: CuTe supplies tensor and layout abstractions
through C++ templates within CUDA, retaining many of the same
underlying implementation decisions.
Their similar category shares describe the broad kinds of edits
performed, while allowing different implementations and performance
within each category.

\paragraph{Lower-level edits are larger, but valid PTX steps
improve performance at a comparable observed frequency.}
Mean edit size increases from $22.1$ LOC for Triton to $52.1$
for CuTe, $55.4$ for CUDA, and $102.3$ for PTX.
A valid PTX transition therefore changes approximately $4.6$
times as many LOC as a Triton transition.
RQ4 also identifies a substantial repair burden: $28.0\%$ of
PTX's encountered errors remain unresolved within the repair
budget, compared with $9.7\%$ for Triton.
Nevertheless, conditional on a step being valid and timed,
PTX improves on the preceding depth in $48.4\%$ of transitions.
This is descriptively close to CUDA's $49.3\%$, CuTe's $46.7\%$,
and Triton's $44.8\%$.

The edit-size pattern is consistent with the additional
implementation work exposed by lower-level representations.
Revising memory staging or address calculations can require
coordinated changes across a larger code region, whereas some
work-mapping adjustments can be expressed through a small
number of parameters.
Representation verbosity may also contribute to the LOC
difference, so edit size alone does not establish correctness
difficulty.
Together with RQ4's repair results, however, it supports an
account in which implementing and repairing low-level changes
places a substantial burden on the model.
The Faster-prev results show that valid PTX edits still frequently
deliver local performance improvements.
This conditional frequency does not establish equal improvement
magnitudes or final performance, and it excludes the unsuccessful
steps that contribute to PTX's overall search cost.

\begin{table}[t]
\centering
\caption{Tensor-core-capable constructs in the best matmul and
convolution kernels, by representation. Broad = presence of any
construct below (a kernel may contain more than one, so columns need
not sum to Broad). Other = native \texttt{TiledMMA}, CUTLASS's
\texttt{gemm\_path}, or \texttt{ldmatrix}.}
\label{tab:tc-usage}
\small
\setlength{\tabcolsep}{4pt}
\begin{tabular}{lccccc}
\toprule
{\footnotesize Repr.} & {\footnotesize Broad} & {\footnotesize wmma} & {\footnotesize mma.sync} & {\footnotesize tl.dot} & {\footnotesize Other} \\
\midrule
Triton & \textbf{75.4\%} & 0.0\% & 0.0\% & \textbf{75.4\%} & 0.4\% \\
CuTe   & 6.9\%  & 4.3\% & 1.3\% & 0.0\% & \textbf{5.6\%} \\
CUDA   & 4.7\%  & \textbf{4.3\%} & 0.4\% & 0.0\% & 0.4\% \\
PTX    & 3.1\%  & 0.0\% & \textbf{3.1\%} & 0.0\% & 0.4\% \\
\bottomrule
\end{tabular}
\end{table}

\paragraph{Higher-level interfaces make tensor-core-capable
paths more accessible to the model.}
Table~\ref{tab:tc-usage} examines another consequence of representation
choice: the presence of tensor-core-capable constructs in the fastest
passing matmul and convolution kernels in our cohort.
Broad counts kernels containing any audited construct; the
individual construct columns can overlap because a kernel may
contain more than one.

Tensor-core-capable constructs appear in $75.4\%$ of the audited
Triton kernels, compared with $6.9\%$ for CuTe, $4.7\%$ for CUDA,
and $3.1\%$ for PTX.
Triton's broad rate is accounted for by \texttt{tl.dot}.
CUDA's observed access is dominated by \texttt{wmma}
($4.3\%$), while PTX's broad rate is accounted for by
\texttt{mma.sync} ($3.1\%$).
CuTe exhibits multiple routes, including \texttt{wmma},
inlined \texttt{mma.sync}, and native or library-based constructs
such as \texttt{TiledMMA} and CUTLASS GEMM paths.

This contrast illustrates how abstraction can make existing
compiler and library support usable by the model.
A high-level operation such as \texttt{tl.dot} lets the model
express a matrix computation while relying on compiler lowering
for much of its hardware-specific realization.
Lower-level interfaces expose more of the operand organization
and surrounding implementation details that the model must
coordinate explicitly.
The observed construct frequencies are consistent with this
difference in accessibility: providing an instruction-level
interface does not ensure that the model will successfully
incorporate it into a competitive kernel. Furthermore, since TF32 is the only FP32
tensor-core path any of these constructs expose on this hardware, all of
them execute at TF32 once invoked -- but because \texttt{tl.dot} is
invoked so much more often (75.4\% of best kernels, versus 3--7\% for
the others), Triton's kernels also run at TF32 far more often in
aggregate, simply as a consequence of how much more frequently tensor
cores are reached for at all.
Because this analysis audits source constructs, it establishes
access to tensor-core-capable paths rather than verifying
executed tensor-core instructions or attributing a particular
speedup to their use.

\subsection{Locally Expressible Transformations: Where Edits Win and Where They Regress}
\label{sec:source-level}

Section~\ref{sec:case-studies} describes what models change on average; here we ask which individual edits win and which lose.
Table~\ref{tab:winreg} summarizes how edits help and hurt.
For each trajectory we take the transition that sped the kernel up most (its \emph{decisive win}, W) and the one that slowed it down most (its \emph{worst regression}, R, kept if at least $1.10\times$ slower), giving 1{,}090 wins and 934 regressions.
Only valid, timed transitions are counted: 3{,}726 for Triton, 3{,}650 for CuTe, 3{,}618 for CUDA, and 2{,}531 for PTX.
Slower and Faster columns give the share of these transitions that are at least $1.25\times$ slower or faster than the previous depth; the rest change by less than that.
The remaining columns describe the W and R edits: their median size in lines of code (LOC), and their type as labelled by an LLM judge from the source difference (Appendix~\ref{app:source}).
An edit is \emph{parameter-only} if only constants or launch arguments change, a \emph{primitive request} if a higher-level construct is swapped in (such as \texttt{tl.dot}), and a \emph{manual rewrite} if the optimization is written out by hand, including any bounds, synchronization, or address and layout management it needs.

\begin{table}[t]
\centering
\caption{Edits that help and hurt, by representation, pooled over models and profiling regimes. Slower and Faster: share of valid transitions at least $1.25\times$ slower or faster than the previous depth. The other columns describe each trajectory's decisive win (W) and worst regression (R): median LOC and edit type. Edit types may not sum to $100\%$ due to rounding.}
\label{tab:winreg}
\small
\setlength{\tabcolsep}{3.5pt}
\begin{tabular}{lcccccccccc}
\toprule
 & \multicolumn{2}{c}{Transitions} & \multicolumn{2}{c}{Median LOC} & \multicolumn{2}{c}{Param-only} & \multicolumn{2}{c}{Primitive} & \multicolumn{2}{c}{Manual rewrite} \\
\cmidrule(lr){2-3}\cmidrule(lr){4-5}\cmidrule(lr){6-7}\cmidrule(lr){8-9}\cmidrule(l){10-11}
Repr. & Slower & Faster & W & R & W & R & W & R & W & R \\
\midrule
Triton & 13.7\% & 15.6\% & 16  & 8   & 40\% & 56\% & 7\% & 2\% & 53\% & 42\% \\
CuTe   & 10.3\% & 15.2\% & 60  & 37  & 18\% & 37\% & 1\% & 0\% & 81\% & 63\% \\
CUDA   & 10.2\% & 17.5\% & 83  & 71  & 8\%  & 20\% & 1\% & 0\% & 92\% & 80\% \\
PTX    & 6.1\%  & 17.1\% & 115 & 135 & 5\%  & 5\%  & 0\% & 0\% & 95\% & 95\% \\
\bottomrule
\end{tabular}
\end{table}

\paragraph{Representation sets the size of a typical edit and of a typical mistake.}
Our results show that Triton edits are small and often only turn a constant, while PTX edits are large rewrites.
The median Triton regression changes 8 LOC and $56\%$ of Triton regressions are parameter-only; the median PTX regression changes 135 LOC and $95\%$ are manual rewrites.
Edits of at most 10 LOC are $61\%$ of Triton transitions but $18\%$ of PTX transitions, and in Triton such a transition is as likely to lose $1.25\times$ as to win it ($13.5\%$ vs.\ $13.2\%$).
The explanation is that Triton exposes decisions such as tile sizes, \texttt{num\_warps}, and the split-K factor as constants, so changing a decision is a one-token edit whose effect is not visible in the source; in lower-level representations the same decision must be rewritten as code.

\paragraph{Representation changes how often an edit hurts, much more than how often it helps.}
Our results show that $6.1\%$ of valid PTX transitions are at least $1.25\times$ slower than their parent, against $13.7\%$ for Triton, while the share that are faster by the same margin is similar in all four ($15.2$--$17.5\%$).
Triton's regressions are also larger when they occur: $43\%$ of its worst regressions are at least $2\times$ slowdowns, against $23\%$ for PTX.
A plausible explanation is that a PTX edit rewrites code the model specifies in full, so its failures are mostly small losses, whereas a Triton constant interacts with compiler decisions the model cannot see.
The type of edit also separates good from bad differently: in Triton, regressions are more often parameter-only than wins ($56\%$ vs.\ $40\%$), while in PTX nearly every win and every regression is a manual rewrite ($95\%$ each).
It is worthy of note that about half of all regressions are undone: after a $1.25\times$ regression, $44$--$58\%$ of trajectories return to within $5\%$ of the earlier time, usually within two transitions.

\begin{figure}[!htbp]
\centering
\includegraphics[width=0.72\linewidth]{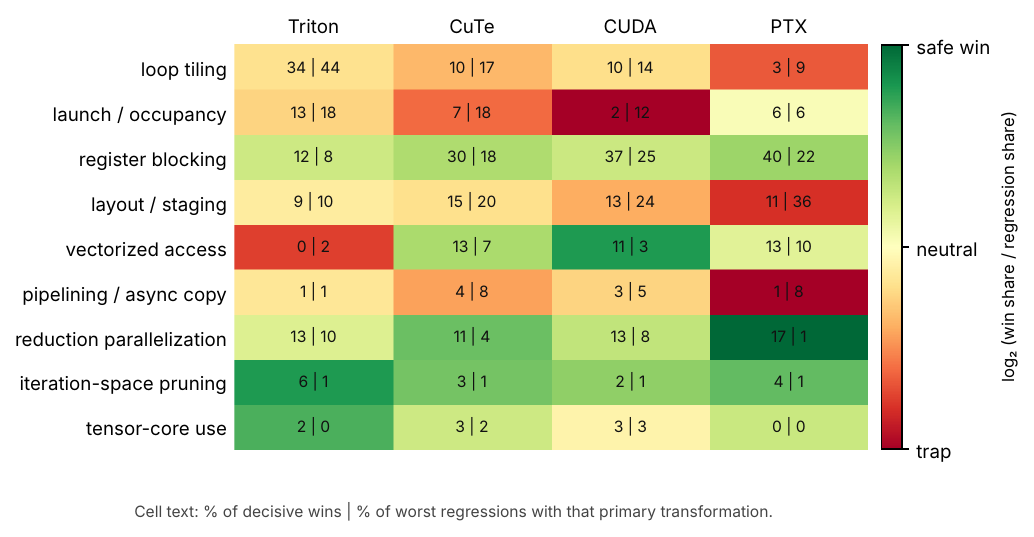}
\caption{Transformation categories among decisive wins and worst
regressions. Each cell reports the percentage of wins $|$
regressions attributed to that transformation within each
representation. Color indicates the $\log_2$ ratio of these
shares (green: more prevalent among wins; red: more prevalent
among regressions). These ratios describe the composition
of observed outcomes, not the probability of success.}
\label{fig:fam}
\end{figure}

\paragraph{Edits local to loop structure pay off everywhere; edits that need global coordination are where lower-level representations lose.}
Fig.~\ref{fig:fam} shows which transformations are behind the wins and the regressions.
Each decisive win and worst regression is labelled with its primary transformation (loop tiling, register blocking, and so on), which is finer-grained than the six categories of Table~\ref{tab:opt-taxonomy}; those cover every classified transition, so the two sets of shares are not comparable.
Each cell gives the share of a representation's wins and the share of its regressions that have that transformation, and is coloured green when the transformation accounts for more of the wins than of the regressions and red when it accounts for more of the regressions.
Reading a row shows how one transformation fares across representations.

Our results show that some transformations pay off in every representation, while others are traps in the lower-level ones.
Register blocking and iteration-space pruning are net wins in all four, and reduction parallelization is a near-pure win in PTX ($17\%$ of wins, $1\%$ of regressions).
Layout/staging (CUDA: $13\%$ of wins, $24\%$ of regressions; PTX: $11\%$ vs.\ $36\%$), software pipelining (PTX: $1\%$ vs.\ $8\%$), and launch/occupancy tuning (CUDA: $2\%$ vs.\ $12\%$; CuTe: $7\%$ vs.\ $18\%$) are the traps.
Loop tiling is the largest Triton category on both sides ($34\%$ of wins, $44\%$ of regressions), because there it is a constant the model can turn at will.
The distinction is which transformations are locally expressible: a loop bound can be changed without knowing what the rest of the kernel assumes, while a staging layout or a launch bound cannot. Additional details are provided in Appendix \ref{app:source}.

\noindent\fbox{\parbox{\dimexpr\linewidth-2\fboxsep-2\fboxrule\relax}{%
\textbf{Finding.} Among valid transitions, representation sets the grain of a model's edits: Triton's small, constant-level edits win and regress about equally often, while PTX's large rewrites regress less often but leave layout and synchronization to the model.
Edits local to loop structure pay off in every representation, whereas staging, pipelining, and launch tuning are where lower-level representations lose.}}

\section{Related work}
\label{sec:related}

\paragraph{Benchmarks for LLM-driven kernel generation.}
KernelBench~\cite{ouyang2025kernelbench} evaluates LLM-generated GPU
kernels by asking a model to replace a PyTorch reference operator with a
custom kernel, scoring the result by correctness and speedup over the
reference. Follow-ons specialize this along different axes -- TritonBench~\cite{li2025tritonbench} and
RealisticTritonBench~\cite{huang2026realistictritonbench} restrict to Triton
and production-sourced tasks; PTXBench~\cite{zhang2026ptxbench}
similarly restricts to architecture-specific PTX, measuring whether
models can exploit low-level instruction features on recent NVIDIA
architectures; Fastkernels~\cite{oliaro2026fastkernels}
and SOL-ExecBench~\cite{lin2026sol} emphasize production relevance
and a theoretical speed-of-light ceiling. None treats representation as
an independent variable: each is scoped to one representation or leaves
the choice to the submission rather than holding it fixed for
comparison.

\paragraph{Single-representation and profiling-specific optimization
systems.} A separate line of work commits to one representation or
profiling strategy and shows it works well on average:
CuTeGen~\cite{saba2026cutegen} targets CuTe;
TritonForge~\cite{li2025tritonforge}, PRAGMA~\cite{lei2025pragma}, and
KernelBand~\cite{ran2025kernelband} build profiling-guided loops for
Triton; GEAK~\cite{wang2025geak} agent-optimizes for Triton specifically,
while KernelEvolve~\cite{liao2025kernelevolve} scales the same kind of
agentic search across heterogeneous NVIDIA, AMD, and Meta accelerator
targets; CudaForge~\cite{zhang2025cudaforge} does the
same for CUDA. Even KernelBench itself evaluates each submission
independently rather than holding a model, task, and budget fixed while
comparing representations. To our knowledge, no prior work treats
representation choice itself as the manipulated variable.

\paragraph{Representation choice in LLM-driven kernel optimization.}
Prior work explores multiple programming representations with different evaluation scopes. AutoKernel~\cite{jaber2026autokernel} supports Triton and CUDA C++ within a single agent framework on the same hardware, but treats them as complementary---Triton for fast iteration and CUDA C++ for maximum control---with representation preassigned per kernel type rather than compared across models and tasks. MultiKernelBench~\cite{wen2025multikernelbench} spans CUDA, AscendC, and Pallas, but couples representation with hardware platform (GPU, NPU, and TPU), attributing the observed gaps chiefly to training-data exposure. More direct comparisons include FlashInfer-Bench's study of language differences in agent-based kernel generation for inference-serving primitives~\cite{xing2026flashinfer} and DataKernelBench's evaluation of model-dependent CUDA--Triton preferences, generation costs, and failure patterns for database-query kernels~\cite{kumar2026datakernelbench}, while CuTeGen separately ablates CUDA versus CuTe and profiling timing for a single model~\cite{saba2026cutegen}.
 
Existing studies can even lead to conflicting recommendations: FlashInfer-Bench favors Triton in its agent-based evaluation of inference-serving kernels, whereas DataKernelBench's strongest overall configuration uses CUDA for database-query kernels~\cite{xing2026flashinfer,kumar2026datakernelbench}. Such differences make it difficult to translate individual findings into guidance for configuring an LLM-driven optimizer. In particular, the existing comparisons do not establish whether the same hardware-profiling schedule remains beneficial as both the representation and model change, or whether models can identify effective representations before generation. We investigate these questions by crossing four representations, five models, and three profiling regimes on the same hardware under a common search procedure and matched repair limits. We connect performance differences to optimization trajectories and repair outcomes, and compare upfront model selection with the opportunities revealed by measured per-kernel results.

\paragraph{Search and training paradigms.}
Orthogonal to representation choice, other work improves \emph{how} a
kernel is found within a fixed representation: evolutionary and
multi-agent search~\cite{jaber2026autokernel,guo2025evoengineer,andrews2025gpu,heidari2026fact,cao2026k}
scales inference-time compute over a wider candidate space, while
supervised fine-tuning and reinforcement-learning
approaches~\cite{chen2026tokens,woo2025tritonrl,su2025cuda} train models for
kernel generation directly rather than relying on in-context iteration.
These are complementary to our study -- better search or training could
be layered onto any of the four representations we evaluate -- but
neither addresses which representation to target, or how that choice
depends on the model's capability.
 
\section{Conclusion}

Our study shows that effective LLM-driven GPU kernel optimization depends on the interaction between programming representation, model capability, workload, and hardware feedback. CuTe yields the best aggregate performance for the two most capable models in our evaluation, while Triton is more effective for the others. Workload variation creates further opportunities for representation selection, but models’ choices do not reliably reflect their demonstrated optimization ability. Profiling also requires careful timing, with immediate feedback benefiting PTX and delayed feedback benefiting Triton on average. Together, these results motivate future optimizers that use measured outcomes to guide representation selection and tailor profiling policies to the model and workload. Evaluating these strategies across broader workloads and hardware platforms is a natural next step.

\section*{Data-Availability Statement}

Our experiments use a fixed 25-task subset of the publicly
available KernelBench benchmark. The research artifacts
comprise the kernel generation and optimization framework,
representation-specific prompts and debugging guides,
generated kernel trajectories, performance measurements,
and source-level analysis data. The complete prompts and debugging guides are available
in our repository at
\url{https://github.com/taratt/kernelscape}.
Reproducing the experiments requires a compatible NVIDIA
GPU, the specified software environment, and access to
the evaluated LLMs.

\bibliographystyle{ACM-Reference-Format}
\bibliography{refs}
\onecolumn
\appendix

\section{Robustness and Uncertainty Analysis}
\label{app:robustness}

We conduct additional analyses to assess the sensitivity of our
results to failed generations, task-level variation, search
policies, optimization budgets, and independent search runs.

\paragraph{Failure-inclusive performance.}
Our primary GM metric conditions on successful kernel generation,
so different configurations may be evaluated on different subsets
of tasks. To assess the effect of this choice, we recompute GM
over all 25 tasks, assigning failed generations the PyTorch
baseline speedup of $1\times$. Correct implementations retain
their measured speedups, including those slower than PyTorch.
For a configuration with $c$ correct tasks, this gives
$\mathrm{GM}_{\mathrm{fallback}}
=\mathrm{GM}_{\mathrm{valid}}^{c/25}$.

Table~\ref{tab:fallback-results} reports the resulting
failure-inclusive GMs alongside the original AM, Correct, and
$\mathrm{fast}_1$ metrics. All five model-level representation
rankings, pooled across profiling regimes, remain unchanged.
Within individual profiling regimes, 14 of 15 complete
representation rankings are preserved. The only reversal occurs
for Kimi K3 without profiling, where CUDA narrowly overtakes
CuTe (1.850$\times$ vs.\ 1.828$\times$).

\begin{table}[t]
\centering
\caption{Failure-inclusive performance across representations
and profiling regimes on the 25-kernel cohort. Failed
generations contribute $1\times$ to GM; AM, Correct, and
$\mathrm{fast}_1$ retain their definitions from
Table~\ref{tab:main-results}. Bold marks the highest
failure-inclusive GM per model and regime. GM values are
reconstructed from rounded main-table values.}
\label{tab:fallback-results}
\scriptsize
\setlength{\tabcolsep}{2.5pt}
\begin{tabular}{@{}llcccc|cccc|cccc@{}}
\toprule
& &
\multicolumn{4}{c|}{No Profiling} &
\multicolumn{4}{c|}{Delayed Profiling} &
\multicolumn{4}{c}{Immediate Profiling} \\
Model & Rep.
& GM & AM & Correct & $\mathrm{fast}_1$
& GM & AM & Correct & $\mathrm{fast}_1$
& GM & AM & Correct & $\mathrm{fast}_1$ \\
\midrule
Kimi K3 & Triton
& 1.738 & 2.43 & 25/25 & 64\%
& 1.662 & 2.29 & 25/25 & 64\%
& 1.680 & 2.40 & 25/25 & 68\% \\
& CuTe
& 1.828 & 2.67 & 23/25 & 72\%
& 1.693 & 2.91 & 24/25 & 68\%
& \textbf{2.060} & 3.07 & 25/25 & 92\% \\
& CUDA
& \textbf{1.850} & 2.52 & 25/25 & 72\%
& \textbf{1.850} & 3.03 & 25/25 & 76\%
& 1.465 & 2.53 & 25/25 & 64\% \\
& PTX
& 1.227 & 1.99 & 25/25 & 44\%
& 1.199 & 2.31 & 25/25 & 56\%
& 1.842 & 3.24 & 25/25 & 76\% \\
\addlinespace[2pt]
Sonnet 5 & Triton
& \textbf{1.500} & 2.12 & 24/25 & 60\%
& \textbf{1.535} & 2.22 & 25/25 & 64\%
& \textbf{1.220} & 1.89 & 25/25 & 52\% \\
& CuTe
& 1.192 & 2.04 & 25/25 & 60\%
& 1.120 & 2.02 & 25/25 & 52\%
& 1.190 & 2.07 & 25/25 & 52\% \\
& CUDA
& 1.127 & 1.91 & 25/25 & 48\%
& 0.919 & 1.83 & 25/25 & 48\%
& 1.040 & 2.04 & 25/25 & 40\% \\
& PTX
& 0.813 & 1.70 & 25/25 & 44\%
& 0.935 & 2.11 & 25/25 & 48\%
& 1.010 & 2.05 & 25/25 & 44\% \\
\addlinespace[2pt]
GPT-5 & Triton
& \textbf{1.270} & 1.74 & 22/25 & 52\%
& \textbf{1.434} & 2.03 & 23/25 & 56\%
& \textbf{1.115} & 1.42 & 22/25 & 52\% \\
& CuTe
& 0.811 & 1.49 & 23/25 & 40\%
& 0.859 & 1.56 & 23/25 & 52\%
& 0.701 & 1.15 & 23/25 & 36\% \\
& CUDA
& 0.918 & 1.77 & 24/25 & 52\%
& 0.917 & 1.56 & 23/25 & 48\%
& 0.889 & 1.78 & 25/25 & 52\% \\
& PTX
& 0.398 & 0.82 & 23/25 & 16\%
& 0.350 & 1.09 & 25/25 & 20\%
& 0.617 & 1.32 & 23/25 & 36\% \\
\addlinespace[2pt]
GPT-5.6 Luna & Triton
& \textbf{1.109} & 1.92 & 23/25 & 36\%
& \textbf{1.569} & 2.67 & 24/25 & 52\%
& \textbf{1.169} & 2.30 & 25/25 & 44\% \\
& CuTe
& 1.015 & 1.73 & 25/25 & 52\%
& 0.849 & 1.52 & 25/25 & 48\%
& 0.907 & 1.56 & 25/25 & 48\% \\
& CUDA
& 0.908 & 1.58 & 25/25 & 52\%
& 0.814 & 1.63 & 25/25 & 44\%
& 0.859 & 1.45 & 23/25 & 40\% \\
& PTX
& 0.512 & 0.95 & 19/25 & 20\%
& 0.344 & 0.75 & 19/25 & 16\%
& 0.512 & 0.73 & 17/25 & 8\% \\
\addlinespace[2pt]
GPT-5.6 Sol & Triton
& 1.798 & 2.36 & 25/25 & 72\%
& 1.654 & 2.44 & 25/25 & 64\%
& 1.600 & 2.32 & 25/25 & 68\% \\
& CuTe
& \textbf{1.857} & 3.22 & 25/25 & 72\%
& \textbf{1.693} & 2.70 & 25/25 & 76\%
& \textbf{1.647} & 2.88 & 25/25 & 76\% \\
& CUDA
& 1.663 & 2.51 & 25/25 & 72\%
& 1.544 & 2.85 & 25/25 & 64\%
& 1.495 & 2.48 & 25/25 & 60\% \\
& PTX
& 1.357 & 2.18 & 25/25 & 56\%
& 1.345 & 1.95 & 25/25 & 60\%
& 1.456 & 2.58 & 25/25 & 60\% \\
\bottomrule
\end{tabular}
\end{table}

\paragraph{Paired task-bootstrap analysis.}
We further assess representation differences using 10,000
paired bootstrap resamples (seed 42). Each comparison is
restricted to tasks for which both configurations generate
correct kernels, ensuring that their GMs are computed over
the same task subset. We report GM ratios with percentile
95\% confidence intervals, pooling log-ratios across
profiling regimes.

Table~\ref{tab:bootstrap-robustness} summarizes the
Triton--CuTe comparisons. Triton's advantage has intervals
excluding parity for Sonnet 5, GPT-5, and GPT-5.6 Luna.
CuTe achieves higher point estimates for Kimi K3 and
GPT-5.6 Sol, but their intervals include parity, indicating
uncertainty in the precise ordering.

\begin{table}[t]
\centering
\caption{Paired common-success task-bootstrap comparisons,
pooled across profiling regimes. Ratios above $1$ favor the
numerator. Intervals are percentile 95\% CIs from 10,000
task resamples.}
\label{tab:bootstrap-robustness}
\small
\setlength{\tabcolsep}{5pt}
\begin{tabular}{llcc}
\toprule
Model & Comparison & GM ratio & 95\% CI \\
\midrule
Kimi K3 & CuTe/Triton
& 1.103 & [0.976, 1.245] \\
GPT-5.6 Sol & CuTe/Triton
& 1.028 & [0.920, 1.157] \\
Sonnet 5 & Triton/CuTe
& 1.210 & [1.042, 1.422] \\
GPT-5.6 Luna & Triton/CuTe
& 1.420 & [1.064, 1.912] \\
GPT-5 & Triton/CuTe
& 1.560 & [1.150, 2.241] \\
\bottomrule
\end{tabular}
\end{table}

The pooled comparisons also favor Triton, CuTe, and CUDA
over PTX, with matched-success GM ratios of 1.880,
1.558, and 1.472, respectively; all three corresponding
95\% intervals exclude parity.

For PTX, Immediate versus No Profiling yields
matched-success GM ratios of 1.502
(95\% CI [1.057, 2.129]) for Kimi K3 and 1.740
([1.236, 2.830]) for GPT-5. The corresponding intervals
for Sonnet 5, GPT-5.6 Sol, and GPT-5.6 Luna include
parity, showing that the observed benefit is less certain
for these models.

\paragraph{Search-policy rationale.}
Our search procedure advances the latest correct candidate
rather than always reverting to the fastest implementation
found so far. This is deliberate: structural optimizations
may initially regress performance but require subsequent
tuning to realize their potential. A greedy acceptance
policy could discard such intermediate states and prevent
the search from exploring these transformations.

We therefore maintain a single active lineage, apply
the same advancement and repair policy across all
representations, and report the fastest correct
implementation encountered at any depth rather than
only the final candidate. More elaborate acceptance or
branching policies would introduce additional
researcher-chosen heuristics whose effectiveness may
depend on representation, potentially confounding the
comparison. We do not claim that our policy is optimal;
alternative search strategies remain untested.

\paragraph{Search-budget sensitivity.}
To examine sensitivity to the optimization budget,
we retrospectively truncate the original trajectories
at depth 8 instead of 10. All five pooled model-level
representation rankings remain unchanged, as do 14
of 15 rankings within individual profiling regimes.
The median GM improvement from the final two
optimization depths is 2.9\%, and 58 of 60 configurations
improve by no more than 10\%. These results suggest
that the principal representation rankings are not
driven primarily by the final two search depths.

\paragraph{Independent-search robustness.}
We also assess variability across independently sampled
optimization trajectories. On 16 matrix multiplication,
convolution, and attention tasks, we compare two
independent searches through depth 6, during which
neither receives profiling feedback. Across 20
model--representation configurations, the resulting
GMs have a Spearman correlation of $\rho=0.955$,
with 26 of 30 pairwise representation orderings
preserved. All four reversals occur in comparisons
whose paired task-bootstrap confidence intervals
include parity in both runs.

We additionally compare two independent, matched-prompt
full-depth Sonnet 5 CuTe searches on all 25 tasks under
the three profiling regimes. Their GMs differ by
2.5--7.1\% across regimes and 4.7\% when pooled.
The pooled representation ranking remains
Triton $>$ CuTe $>$ CUDA $>$ PTX with either run.
Triton also remains the leading representation under
each profiling regime, although CuTe and CUDA exchange
positions under No Profiling. These replications provide
additional evidence of ranking stability, while only
the CuTe trajectories are independently repeated in
the full-depth comparison.

\paragraph{Profiling-delay sensitivity.}
Our original Delayed Profiling schedule introduces hardware
feedback after depths 2, 3, 5, or 6 depending on the operator.
To assess sensitivity to these thresholds, we independently
rerun the Delayed Profiling condition with a uniform
depth-6 start for four models across all four representations,
using the same 25-kernel cohort.

Table~\ref{tab:delay-sensitivity} compares the original
and uniform-delay results using failure-inclusive GM.
The representation rankings within the Delayed Profiling
regime remain identical for all four models, and 15 of
16 model--representation GMs change by less than 10\%.
The only larger change occurs for GPT-5.6 Sol with PTX,
which improves from 1.345$\times$ to 1.493$\times$.

When considering all three profiling regimes, the pooled
representation rankings remain unchanged for all four
models, and the ordering of profiling schedules is
preserved for 15 of 16 model--representation pairs.
The exception is GPT-5.6 Sol with PTX, for which
Delayed Profiling moves from the lowest to the highest
GM. These results suggest that the principal
representation preferences are relatively insensitive
to the exact delay threshold, although independent
search variability prevents attributing individual
performance differences solely to feedback timing.

\begin{table}[t]
\centering
\caption{Sensitivity to the delayed-profiling threshold.
Failure-inclusive GM speedup over 25 tasks under the
original operator-dependent schedule and a uniform
start after depth 6. Bold marks the highest GM within
each model and schedule.}
\label{tab:delay-sensitivity}
\small
\setlength{\tabcolsep}{4pt}
\begin{tabular}{@{}llcccc@{}}
\toprule
Model & Schedule & Triton & CuTe & CUDA & PTX \\
\midrule
Kimi K3
& Original
& 1.662 & 1.693 & \textbf{1.850} & 1.199 \\
& Uniform $d_6$
& 1.657 & 1.706 & \textbf{1.835} & 1.189 \\
\addlinespace[2pt]
Sonnet 5
& Original
& \textbf{1.535} & 1.120 & 0.919 & 0.935 \\
& Uniform $d_6$
& \textbf{1.520} & 1.131 & 0.912 & 0.879 \\
\addlinespace[2pt]
GPT-5.6 Luna
& Original
& \textbf{1.569} & 0.849 & 0.814 & 0.344 \\
& Uniform $d_6$
& \textbf{1.437} & 0.841 & 0.791 & 0.376 \\
\addlinespace[2pt]
GPT-5.6 Sol
& Original
& 1.654 & \textbf{1.693} & 1.544 & 1.345 \\
& Uniform $d_6$
& 1.641 & \textbf{1.731} & 1.547 & 1.493 \\
\bottomrule
\end{tabular}
\end{table}

\paragraph{Limitations.}
The paired task-bootstrap intervals characterize
variation across the selected benchmark tasks, not
variability across independent LLM optimization runs.
They are exploratory and are not adjusted for multiple
comparisons. Although the independent-search and
budget-sensitivity analyses support the stability
of the principal representation trends, they do not
constitute full independent replications of all 60
experimental configurations. Our conclusions remain
conditional on the selected workloads, models,
hardware, and common search policy.

\section{Cross-representation lowering: switching from CuTe to PTX mid-Search}
\label{sec:cute-ptx-switch}
 
RQ2's oracle-versus-self-selection comparison shows real headroom in
picking the right representation for a kernel, but it only compares
representations used consistently for an entire trajectory. A separate
question is whether a single trajectory can capture more of that
headroom by \emph{switching} representation partway through -- using a
higher-level representation to find a good structure quickly, then
dropping to a lower-level one to fine-tune it. We ran this as a
single-model case study with Kimi~K3, our highest-capability model
(Table~\ref{tab:repr-profile}): depths 0--5 were optimized in CuTe
without profiler feedback, the fastest correct CuTe implementation was
then compiled to PTX, and five further profiler-guided, PTX-only
optimization steps were run for depths 6--10, matching the total search
depth of every other condition. The switch
is not a new cohort -- it is still evaluated against all 25 kernels,
using the same GM, AM, Correct, and $\mathrm{fast}_1$ definitions as
every other cell in Table~\ref{tab:main-results}
(\S\ref{sec:evalmetrics}). Its Correct count is $23/25$: CuTe
optimization without profiling (depths 0--5) produces a valid
implementation for only 23 of the 25 kernels for Kimi~K3. Table~\ref{tab:cute-ptx-switch} reports this switch row
alongside Kimi~K3's own Immediate-Profiling and No-Profiling rows from
Table~\ref{tab:main-results}, unchanged.

\paragraph{The switch matches PTX's own full-budget result and falls
short of CuTe.} Table~\ref{tab:cute-ptx-switch} shows the switch's GM
($1.841\times$) is essentially tied with PTX profiled from the start
($1.842\times$). By AM and
$\mathrm{fast}_1$ the switch is instead the weakest of the four
($2.58\times$, $72\%$), reflecting fewer large individual wins than any
baseline. 
Both CuTe conditions outperform the switch in GM
and AM, while the switch matches No-Profiling
CuTe on $\mathrm{fast}_1$.

Isolating just the PTX stage's own contribution -- final depth-10 time
against the CuTe time it started from, on the 22 of these 23 kernels
that completed through depth 10 (one kernel has a
valid result only through depth 9 and is left out of this specific
comparison) -- PTX-only tuning reduced runtime by a further $6.5\%$
geometrically, with 9 of 22 kernels improving by more than $1\%$, 6
essentially unchanged, and 7 regressing by more than $1\%$.
 
\paragraph{The PTX stage is volatile, not simply stalled.} Looking at
every individual depth-to-depth step within the PTX-only stage, rather
than just its net start-to-end effect, shows that the muted aggregate
gain is not because the model ran out of things to try. Of the 114
depth-to-depth transitions across the 23 kernels' PTX steps, $43.9\%$
improve on the previous depth and $37.7\%$ make it worse, with only
$18.4\%$ unchanged; 22 of the 23 kernels regress at least once
somewhere in their five PTX steps. For 12 of the 23 kernels, the best
implementation found anywhere in the full ten-depth trajectory is still
the one selected at the end of the CuTe stage meaning none of the five
subsequent PTX-only steps ever improves on it.

\paragraph{PTX compiled from CuTe is a different, and likely harder
code to optimize than PTX written from scratch.} PTX lowered from CUTLASS/CuTe's C++
templates is a mechanically generated artifact -- address arithmetic
expanded out of template parameters, loops unrolled, and predicates
inserted by the compiler -- rather than code the model composed and has
been revising, instruction by instruction, since depth 0, as it does in
the from-scratch PTX trajectories underlying
Table~\ref{tab:opt-taxonomy}. Auditing and safely changing unfamiliar,
compiler-authored code in only five steps is a harder task than
extending code the model wrote itself, which is consistent with the
high regression rate above: the model is not idle, it is frequently
guessing wrong on code it did not write. The edits it does make support
this reading -- register and occupancy tuning, address-arithmetic
simplification, control-flow and predicate cleanup, memory-instruction
tuning, instruction scheduling and unrolling, and shared-memory or
reduction refinements are all local adjustments to structure already
present in the compiled code, not the kind of retiling or
redecomposition that a model authoring PTX from depth 0 can and does
attempt.
 
\noindent\textbf{Finding.} Combining representations within a single
trajectory does not beat committing to one: for our highest-capability
model, switching from CuTe to PTX partway through search performs about
the same as running PTX with profiling from the start, and clearly
behind either CuTe condition. This is not because the switch's kernels
were already at a performance ceiling -- other conditions routinely find
more headroom on the very same kernels -- but because the late PTX stage
hands the model an unfamiliar, compiler-generated artifact to edit under
a five-step budget, and it frequently guesses wrong rather than steadily
improving it. We report this as a single-model, 23-of-25-kernel case
study rather than a general claim about representation-switching.

\begin{table}[t]
\centering
\caption{Kimi~K3 case study: switching from CuTe to PTX mid-trajectory,
against three single-representation baselines, on the same 25-kernel
cohort and the same GM/AM/Correct/$\mathrm{fast}_1$ definitions as
Table~\ref{tab:main-results} (\S\ref{sec:evalmetrics}). The first three
rows are Kimi~K3's Immediate-Profiling and No-Profiling cells from
Table~\ref{tab:main-results}, unchanged. Bold marks the best value per
column.}
\label{tab:cute-ptx-switch}
\small
\setlength{\tabcolsep}{5pt}
\begin{tabular}{lcccc}
\toprule
Condition & GM & AM & Correct & $\mathrm{fast}_1$ \\
\midrule
CuTe, profiled from start & \textbf{2.060} & 3.07 & \textbf{25/25} & \textbf{92\%} \\
PTX, profiled from start  & 1.842 & \textbf{3.24} & \textbf{25/25} & 76\% \\
CuTe, no profiling        & 1.926 & 2.67 & 23/25 & 72\% \\
CuTe$\to$PTX (switch)     & 1.841 & 2.58 & 23/25 & 72\% \\
\bottomrule
\end{tabular}
\end{table}
\section{Source-Level Analysis: Additional Evidence}
\label{app:source}

This appendix provides the data definitions and annotation procedure underlying
Table~\ref{tab:winreg} and Fig.~\ref{fig:fam}, examines the relationship between
edit size and performance, and presents representative source-level changes.
All examples come from the optimization trajectories evaluated in the main
study and use the same correctness and timing procedures.

\subsection{Data Construction}
\label{app:source:data}

We retain one canonical optimization tree for each combination of model,
representation, profiling regime, and kernel, excluding repair, backup, and
depth-extension variants. A \emph{step} is a parent--child transition for which
both implementations are valid and their execution times are measured by the
benchmark harness. Across all models and profiling regimes, this yields
3{,}726 Triton, 3{,}650 CuTe, 3{,}618 CUDA, and 2{,}531 PTX steps. Only
0.1--0.6\% of transitions from a valid parent produce an invalid child;
these are excluded from the source-level outcome analysis.

We use two complementary views of these steps. The step-level analysis
includes every valid, timed transition and considers a change of at least
$1.25\times$ in either direction to be a substantial improvement or
regression. For the transformation-level analysis, we identify the
\emph{decisive win} (largest speedup) and \emph{worst regression} (largest
slowdown) in each trajectory, retaining a regression only when it slows
execution by at least $1.10\times$. The resulting sample contains
1{,}090 wins and 934 regressions: respectively 289/277 for Triton,
284/254 for CuTe, 287/249 for CUDA, and 230/154 for PTX.

Edit size is the number of lines added plus lines removed, following
\texttt{git diff --numstat}; replacing one line therefore counts as two
lines of code (LOC) changed. This measures the extent of a source edit,
not the number of distinct optimization decisions it contains.

\subsection{Transformation Annotation}
\label{app:source:labels}

GPT-5.6 Sol labels each decisive win and worst regression using the source
before and after the edit. We also manually inspected a subset of the assigned labels
to assess their consistency with the underlying source changes. The judge assigns a primary \emph{transformation}
and a \emph{realization type}, together with an excerpt of the diff supporting
its classification. The nine transformation classes are loop tiling,
launch/occupancy, register blocking, layout/staging, vectorized access,
pipelining/async copy, reduction parallelization, iteration-space pruning,
and tensor-core use. These are the rows of Fig.~\ref{fig:fam} and are more
fine-grained than the six-category taxonomy used for all valid
transitions in the main analysis.

The realization types distinguish \emph{parameter-only} edits (changing a
constant or flag), \emph{primitive requests} (expressing an operation through
a provided construct such as \texttt{tl.dot}), and \emph{manual rewrites}
(implementing the change through explicit code). Manual rewrites include
any necessary indexing, synchronization, address calculations, or register
and layout management. The categories describe how a transformation is
expressed, not the amount of work delegated to the compiler at runtime.

Because the decisive-win and worst-regression samples select extreme
transitions, the percentages in Fig.~\ref{fig:fam} describe the
\emph{composition} of those samples. They are not estimates of a given
transformation's probability of succeeding.

\subsection{Edit Outcomes and Size}
\label{app:source:figs}

\begin{figure}[!htbp]
\centering
\includegraphics[width=\linewidth]{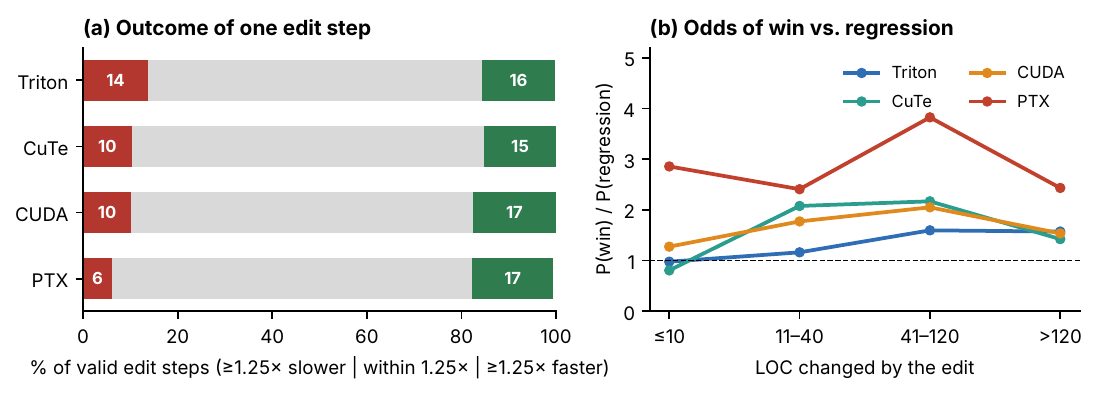}
\caption{Outcomes of valid, timed transitions. (a)~Percentage of steps
at least $1.25\times$ slower, within a factor of $1.25$, or at least
$1.25\times$ faster than their parent. (b)~Ratio of substantial-improvement
to substantial-regression probabilities, grouped by LOC changed.}
\label{fig:risk}
\end{figure}

Figure~\ref{fig:risk}(a) considers all valid, timed steps rather than only
trajectory extremes. Substantial slowdowns occur in 13.7\% of Triton steps,
10.3\% of CuTe steps, 10.2\% of CUDA steps, and 6.1\% of PTX steps; the
corresponding improvement rates are 15.6\%, 15.2\%, 17.5\%, and 17.1\%.
Thus, among edits that pass validation, PTX exhibits fewer large
regressions, even though its overall search has a higher repair burden
(RQ4). Figure~\ref{fig:risk}(b) conditions on edit-size bins and
plots the ratio of the probability of a substantial improvement to that
of a substantial regression. Ratios above one indicate more improvements
than regressions within the bin, not a guarantee that a proposed edit
will succeed.

\begin{figure}[!htbp]
\centering
\includegraphics[width=\linewidth]{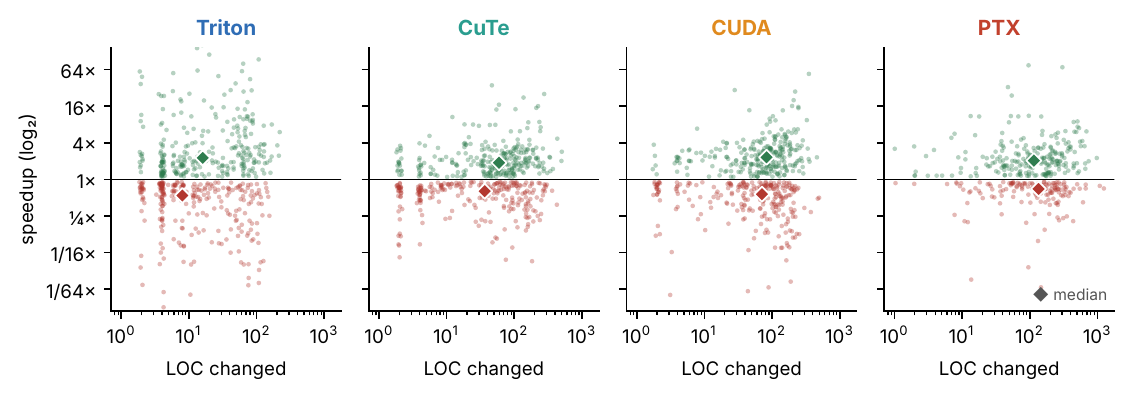}
\caption{Size and runtime effect of each decisive win (green) and worst
regression (red), by representation. Edit size counts added plus removed
LOC; speedup is relative to the parent step. Diamonds mark group medians.
Both axes are logarithmic.}
\label{fig:size}
\end{figure}

Figure~\ref{fig:size} instead plots the decisive wins and worst regressions
used in Fig.~\ref{fig:fam}. Triton's selected edits cover a wide range of
outcomes at small edit sizes, whereas PTX's selected changes tend to be
larger. This distinction is also visible in Table~\ref{tab:winreg}: the
median worst regression changes 8 LOC in Triton, compared with 135 LOC
in PTX. Edit size partly reflects representation verbosity, however, and
cannot by itself establish the difficulty of making an edit correctly.

\subsection{Representative Source-Level Transformations}
\label{app:cases}

We next examine five examples that illustrate why the size of a source
change is not necessarily proportional to its performance effect. All
examples are taken from actual trajectory transitions; the listings show
source excerpts with unchanged context omitted. Reported times are mean
kernel execution times before and after the edit. Table~\ref{tab:cases}
summarizes the examples and their variants.

\begin{table}[!htbp]
\centering
\caption{Representative source edits. LOC counts lines added plus removed;
the runtime effect compares each edited kernel with its parent.}
\label{tab:cases}
\small
\setlength{\tabcolsep}{4pt}
\renewcommand{\arraystretch}{1.08}
\begin{tabular}{@{}llrlp{0.46\linewidth}@{}}
\toprule
Case & Rep. & LOC & Effect & Transformation \\
\midrule
C1a & Triton & 4 & $25\times$ faster & Split-K factor and atomic accumulation \\
C1b & CUDA & 29 & $29.5\times$ faster & Explicit split-K partition and accumulation \\
C1c & Triton & 2 & $54\times$ slower & Increases \texttt{BLOCK\_K} from 64 to 128 \\
C2a & Triton & 2 & $59.7\times$ faster & Replaces broadcast reduction with \texttt{tl.dot} \\
C2b & Triton & 2 & $37\times$ faster & Enables TF32 arithmetic \\
C3 & CUDA & 2 & $7.95\times$ slower & Changes the \texttt{\_\_launch\_bounds\_\_} hint \\
C4 & CUDA & 3 & $79\times$ slower & Removes the thread-stride increment \\
C5a & Triton & 12 & $4.1\times$ faster & Prunes triangular iteration space \\
C5b & PTX & 4--8 & $3.1$--$5.6\times$ faster & Adjusts triangular loop bounds and predicates \\
\bottomrule
\end{tabular}
\end{table}

\noindent\textit{C1: Small parameter edits can produce large swings
(kernel 6, matrix multiplication with large $K$).}
In GPT-5's No-Profiling Triton trajectory, increasing \texttt{SPLIT\_K}
from 1 to 32 and replacing a store with atomic accumulation reduces
runtime from 33.4 to 1.32\,ms ($25\times$). This changes two source lines
(4 LOC under our diff-size measure):
\begin{lstlisting}[basicstyle=\ttfamily\footnotesize,breaklines=true,columns=fullflexible,keepspaces=true,showstringspaces=false]
-SPLIT_K: int = 1
+SPLIT_K: int = 32
 ...
-    tl.store(c_ptrs, acc, mask=mask_m[:, None] & mask_n[None, :])
+    tl.atomic_add(c_ptrs, acc, mask=mask_m[:, None] & mask_n[None, :])
\end{lstlisting}
This example illustrates how a short parameterized edit can express a
substantial change in work partitioning without requiring the model to
rewrite the surrounding kernel structure.

GPT-5 also implements split-K in CUDA under Immediate Profiling. There,
the transformation changes 29 LOC: the code adds a \texttt{split\_k}
argument, partitions the reduction dimension using \texttt{blockIdx.z},
uses atomic accumulation, and enables splitting only when $K>16384$.
Runtime falls from 188 to 6.37\,ms ($29.5\times$). The two edits express
the same broad optimization, but Triton adjusts an existing parameter
and store operation while CUDA explicitly changes the work partition.

A small Triton parameter edit can also cause a severe regression. In the
same kernel, increasing \texttt{BLOCK\_K} from 64 to 128 increases
runtime from 2.23 to 121\,ms ($54\times$ slower). A change from 32 to 64
in Kimi K3's trajectory increases runtime from 3.42 to 96.1\,ms
($28\times$ slower). These cases illustrate the need for measured
feedback when optimizing parameterized kernel configurations.

\noindent\textit{C2: A primitive request can replace an explicit
computation.}
In an attention kernel, GPT-5.6 Luna replaces a broadcasted
multiply-and-reduce expression with \texttt{tl.dot}:
\begin{lstlisting}[basicstyle=\ttfamily\footnotesize,breaklines=true,columns=fullflexible,keepspaces=true,showstringspaces=false]
-        acc = acc * alpha[:, None] + tl.sum(p[:, :, None] * v[None, :, :], axis=1)
+        acc = acc * alpha[:, None] + tl.dot(p, v.to(tl.float32), out_dtype=tl.float32)
\end{lstlisting}
This two-LOC edit reduces runtime from 49.4 to 0.827\,ms
($59.7\times$), the largest improvement per changed LOC in the
analyzed sample. The source no longer materializes the broadcasted
product explicitly; the matrix operation is instead expressed in a form
that the Triton compiler can lower using its optimized implementations.
The source-level observation does not establish which instructions were
executed.

A second form of small but consequential edit changes the permitted
arithmetic mode. On a convolution, Sonnet 5 changes
\texttt{allow\_tf32=False} to \texttt{True}, reducing runtime from 117
to 3.15\,ms ($37\times$). Six additional Triton decisive wins change
\texttt{input\_precision} from \texttt{ieee} to \texttt{tf32} or
\texttt{tf32x3}, with improvements of $1.9$--$5.8\times$. By contrast,
six of the nine precision-related worst regressions involve explicit
WMMA/TF32 rewrites in CUDA or CuTe; the nine regressions have a median
slowdown of $2.0\times$. These edits involve arithmetic-mode changes as
well as optimization. Although our validation policy permits TF32 and
checks the required output tolerance, we report precision-related edits
separately rather than treating their speedups as evidence of a purely
structural representation advantage.

\noindent\textit{C3: A launch hint changes resource allocation
(kernel 1, square matrix multiplication).}
In a Sonnet 5 CUDA trajectory, the only source change is the second
argument to \texttt{\_\_launch\_bounds\_\_}:
\begin{lstlisting}[basicstyle=\ttfamily\footnotesize,breaklines=true,columns=fullflexible,keepspaces=true,showstringspaces=false]
-__global__ __launch_bounds__(256, 2) void matmul_kernel(const float* __restrict__ A,
+__global__ __launch_bounds__(256, 3) void matmul_kernel(const float* __restrict__ A,
\end{lstlisting}
Execution time increases from 3.22 to 25.6\,ms ($7.95\times$ slower).
The computation expressed by the source is unchanged, but the annotation
asks the compiler to accommodate at least three 256-thread blocks per SM.
On the evaluated GPU, this corresponds to a nominal register budget of
$65536/(3\cdot256)\approx85$ registers per thread, before other allocation
constraints. The kernel maintains an $8\times8$ accumulator per thread;
register pressure and spilling are therefore plausible explanations, but
we did not measure spills and do not claim to establish the mechanism.

Similar changes produce regressions from 2.92 to 24.6\,ms in another step
and from 31.4 to 265\,ms in the CUDA portion of a CuTe kernel (kernel 70).
Across the selected extremes, launch-bounds changes appear in 17 worst
regressions (nine CUDA and eight CuTe; median $2.6\times$ slower), compared
with two decisive wins. The source edit is local, but its performance
impact depends on resource constraints outside the edited expression.

\noindent\textit{C4: Correct outputs can conceal redundant work
(kernel 75, grouped transposed convolution).}
A CUDA edit introduces a batch index from \texttt{blockIdx.z} while
removing the thread-stride increment in the output-element loop:
\begin{lstlisting}[basicstyle=\ttfamily\footnotesize,breaklines=true,columns=fullflexible,keepspaces=true,showstringspaces=false]
+    const int n = blockIdx.z;
 ...
     for (int n = 0; n < N; ++n) {
-        for (int e = e_start + threadIdx.x; e < e_end; e += blockDim.x) {
+        for (int e = e_start; e < e_end; ++e) {
\end{lstlisting}
Despite passing the benchmark's correctness checks, the edited kernel
slows from 5.29 to 420\,ms ($79\times$). The retained batch loop and
removed thread stride suggest an incomplete work-partitioning change:
multiple threads can traverse the same output-element range instead of
dividing it. Output validation does not detect redundant work and does
not by itself prove the absence of concurrent-write hazards. This case
illustrates the performance consequences of changing explicit thread
iteration spaces without updating the surrounding work mapping.

\noindent\textit{C5: Local iteration-space pruning transfers across
representations (kernel 14, upper-triangular matrix multiplication).}
Iteration-space pruning appears among decisive wins in all four
representations but accounts for only about 1\% of the selected worst
regressions in each (Fig.~\ref{fig:fam}). In Triton, GPT-5.6 Luna adds an
early return for output tiles outside the required triangle and tightens
the reduction bounds, obtaining a $4.07\times$ speedup with 12 LOC changed.
In PTX, Kimi K3 implements the corresponding idea by changing the loop
start and exit predicates (4 LOC, 2.19 to 0.717\,ms, $3.05\times$):
\begin{lstlisting}[basicstyle=\ttfamily\footnotesize,breaklines=true,columns=fullflexible,keepspaces=true,showstringspaces=false]
-    mov.u32 %r13, 0;          // k0 = 0
+    mov.u32 %r13, %r6;        // start from row0
 ...
+    setp.le.s32 %p0, %r13, %r8;
+    and.pred %p7, %p7, %p0;
\end{lstlisting}
GPT-5.6 Luna obtains a $5.65\times$ improvement in PTX (14.4 to
2.55\,ms, 8 LOC) by computing the start and end bounds using
\texttt{mul.lo} and \texttt{min.u32}. Unlike staging or layout changes,
these edits principally modify loop bounds and predicates. They
illustrate an optimization that can remain locally expressible even
when the representation exposes instruction-level details; their
presence among extreme wins should not be read as an unconditional
success rate for pruning edits.

\subsection{Implications for Representation Design}
\label{app:source:impl}

These examples suggest several design directions rather than establishing
requirements for a new GPU language. First, parameterized interfaces make
complex scheduling choices inexpensive to express, but the split-K and
\texttt{BLOCK\_K} examples show why useful parameter ranges and associated
performance costs are difficult to infer from source code alone. Coupling
such parameters to performance feedback or resource constraints could
make optimization choices easier to evaluate.

Second, compiler-facing resource and numerical contracts matter even
when the source edit is small. Launch bounds can indirectly constrain
register allocation, while precision flags can select substantially
different arithmetic paths. Making these consequences more explicit to
the optimizer could reduce regressions and make performance comparisons
more interpretable.

Finally, the triangular-kernel examples suggest that useful loop-bound
and iteration-space control should remain accessible, while the
layout/staging and pipelining patterns in Fig.~\ref{fig:fam} highlight
the difficulty of coordinating memory movement and synchronization in
lower-level code. An effective representation for LLM optimization may
therefore benefit from exposing local work-partitioning decisions while
providing compiler-checked abstractions for transformations with
non-local correctness and resource obligations.

\end{document}